\documentclass[11pt,a4paper]{article}

\usepackage{jheppub}

\usepackage{graphicx}
\usepackage{amsmath,amsfonts,amssymb,mathtools}
\usepackage{array}
\usepackage{bbold}
\usepackage{bm}
\usepackage{etoolbox}
\usepackage{xcolor}
\usepackage{booktabs}
\makeatletter
\def\@fpheader{\phantom{:-)}}
\makeatother

\makeatletter

\protected\def\medhat{\mathpalette{\medaccent@make\widehat}}
\protected\def\medtilde{\mathpalette{\medaccent@make\widetilde}}

\newcommand{\medaccent@make}[3]{\hbox{%
  \mathsurround=0pt
  \setbox0=\hbox{$#2#3$}%
  \dimen@=0pt
  \ifnum\skewchar\textfont1>-1
    \mathchardef\medaccent@probe=\numexpr"7100+\skewchar\textfont1\relax
    \setbox2=\hbox{$#2#3\medaccent@probe$}%
    \setbox4=\hbox{$#2#3{}\medaccent@probe$}%
    \dimen@=\dimexpr\wd2-\wd4\relax
  \fi
  \rlap{\kern\dimen@\hbox to \wd0{%
    \hss\scalebox{0.8}[1]{$#2#1{\phantom{#3}}$}\hss}}%
  \box0}}

\makeatother

\newcommand{\eq}[1]{\begin{equation}#1\end{equation}}
\newcommand{\eqa}[1]{\begin{align}#1\end{align}}

\newcommand{\eqsp}[1]{\begin{equation}\begin{split}#1\end{split}\end{equation}}

\def\ie{\begin{equation}\begin{aligned}}
\def\fe{\end{aligned}\end{equation}}

\newcommand{\mrm}[1]{\mathrm{#1}}
\newcommand{\mcal}[1]{\mathcal{#1}}
\newcommand{\pqty}[1]{\left(#1\right)}
\newcommand{\order}[1]{\mcal{O}\pqty{#1}}

\DeclareMathOperator{\sech}{sech}

\newcommand{\ssinh}{s_\rho}
\newcommand{\ccosh}{c_\rho}
\newcommand{\ttanh}{t_\rho}

\title{A spacetime approach to string stars in AdS\textsubscript{3} with pure NS-NS flux}

\author[]{Luis Apolo$^{\,a}$,}
\author[]{Wen-Xin Lai$^{\,b}$,}
\author[]{Xiaoyi Shi$^{\,c}$,}
\author[]{Wei Song$^{\,d,e}$ and}
\author[]{Fengjun Xu$^{\,a}$}

\emailAdd{apolo@bimsa.cn}
\emailAdd{laiwenxin@ucas.ac.cn}
\emailAdd{xiaoys5@uw.edu}
\emailAdd{wsong2014@mail.tsinghua.edu.cn}
\emailAdd{fengjun.john.xu@gmail.com}

\affiliation[a]{Beijing Institute of Mathematical Sciences and Applications, Beijing 101408, China}
\affiliation[b]{Kavli Institute for Theoretical Sciences, University of Chinese Academy of Sciences, Beijing 100190, China}
\affiliation[c]{Department of Physics, University of Washington, Seattle, WA 98195, USA}
\affiliation[d]{Yau Mathematical Sciences Center, Tsinghua University, Beijing 100084, China}
\affiliation[e]{Department of Mathematical Sciences, Tsinghua University, Beijing 100084, China}

\abstract{We study winding string condensation in AdS$_3$ with pure NS-NS flux in the limit where the curvature radius is much larger than the string length. We construct backreacted string star solutions using a two-derivative effective action for the singly wound thermal scalar coupled to two-dimensional NS-NS gravity. The flat-space Hagedorn temperature, which lies strictly below the Hagedorn temperature of AdS$_3$, marks the threshold above which the gravitational backreaction of smooth string stars violates the Brown–Henneaux boundary conditions. At the threshold, we obtain a closed-form nodeless solution that we continue analytically and numerically to lower and higher temperatures. We also find a discrete family of string stars with a nonzero number of radial nodes. Finally, we compare the free energies of thermal AdS$_3$, nonrotating BTZ black holes, and their respective thermal and spatial winding condensates. At and below the flat-space Hagedorn temperature, the string star has the highest free energy among the three saddles and is both unstable and subdominant in the canonical ensemble.
}

\let\originaltilde\tilde
\newcommand{\stretchedtilde}[2]{%
  \scalebox{1.25}[1]{%
    $\mathsurround=0pt#1\skew{1}\originaltilde{%
      \scalebox{0.8}[1]{$\mathsurround=0pt#1#2$}%
    }$%
  }%
}
\renewcommand{\tilde}[1]{\mathpalette\stretchedtilde{#1}}

\begin{document}
\maketitle
\flushbottom

\section{Introduction}
Understanding the microscopic origin of black hole entropy and the
transition between black holes and fundamental strings remains a central
problem in quantum gravity.
In asymptotically flat space, when the Schwarzschild radius of a black
hole shrinks to the string scale, its Hawking temperature approaches the
Hagedorn temperature and its Bekenstein--Hawking entropy matches
parametrically that of a highly excited fundamental string of the same
mass~\cite{Susskind:1993ws,Horowitz:1996nw}. To probe the string side of this correspondence dynamically,
Horowitz and Polchinski studied a self-gravitating long string slightly
below the Hagedorn temperature~\cite{Horowitz:1997jc,Damour:1999aw}.
In the Euclidean description, the exponential growth in the density of string states is captured by a light complex scalar winding once around the thermal circle~\cite{Atick:1988si,Kruczenski:2005pj}. A condensate of this thermal winding mode locally shrinks the thermal circle, lowering its own winding energy. As a result, it binds into a localized configuration known as a \emph{string star}.
Despite lacking a horizon, this classical saddle carries a nonzero
tree-level entropy \cite{Chen:2021dsw}. More recently, string-star
saddles and the black hole/string transition have been explored across a variety of settings, including worldsheet and small-black-hole descriptions \cite{Balthazar:2022hno,Balthazar:2022szl}, higher spacetime dimensions \cite{Bedroya:2024igb}, and black-string and compact-circle phases \cite{Chu:2024ggi,Emparan:2024mbp,Chu:2025fko}.

Extending the Horowitz--Polchinski framework to Anti-de Sitter space
places the black hole/string transition in a holographic setting
\cite{Urbach:2022xzw,Urbach:2023npi}. Among AdS spacetimes, $\mathrm{AdS}_3$
supported by pure NS-NS flux is especially tractable. String theory on
this background admits an exact worldsheet description via an
$\mrm{SL}(2,\mathbb{R})$ WZW model \cite{Maldacena:2000hw,Maldacena:2000kv} whose Hagedorn behavior is governed by a continuum of long strings
\cite{Lin:2007gi,Berkooz:2007fe,Mertens:2014nca}. In a thermal AdS geometry, the proper length of the Euclidean time circle grows radially outward, generating a confining potential for a
string wound around the thermal circle. In $\mathrm{AdS}_3$ with pure
NS-NS flux, however, the coupling of the winding string to the
Kalb--Ramond $B$-field {precisely cancels} this radial growth,
leaving the background winding mass constant throughout the bulk
\cite{Berkooz:2007fe,Mertens:2014nca,Urbach:2023npi}. As one approaches
the pure NS-NS limit from mixed-flux backgrounds, the confining
potential flattens out and a string star expands to the AdS scale
\cite{Urbach:2023npi}. In this limit, worldsheet conformal perturbation
theory was used in \cite{Agia:2023skp} to derive and numerically study
the leading condensate equations near the flat-space Hagedorn
temperature (see also \cite{Seitz:2025wpc} for rotating generalizations).

A direct spacetime description of the full backreacted geometry,
however, has remained largely unexplored. In this paper, we develop
this approach to investigate winding string condensation on
$\mathrm{AdS}_3$ with pure NS-NS flux. We formulate an effective description of a winding string coupled to gravity and the NS-NS fields, obtain analytic and numerical results for the full backreacted
geometry, and determine the solution space and phase structure of the
resulting theory.

Our starting point is the two-dimensional gravitational theory obtained by reducing three-dimensional NS-NS gravity along the thermal circle. We couple this theory to a singly wound thermal scalar via a two-derivative
effective action, with the winding mass fixed by the bosonic $\mathrm{SL}(2,\mathbb{R})$ string spectrum. Focusing on the large-$k$ limit (where $k=\ell^2/\alpha'\gg 1$ and $\ell$
is the AdS radius), we parametrize the inverse temperature $\beta$
relative to the $\mathrm{AdS}_3$ Hagedorn value $\beta_H$ by
\begin{equation}
 \beta^2 = \beta_H^2 + \frac{4\pi^2\alpha'}{k}\,b^2,
 \qquad b> 0.
 \label{eq:intro-temperature}
\end{equation}
At leading order in $1/k$, the equations of motion in the nonrotating
case reduce to
\begin{equation}\label{eqchi}
 \mathcal L\chi = (b^2 - 1 + 8\mathcal U)\chi, \qquad
 \mathcal L\,\mathcal U = 4\chi^2, \qquad  \mathcal L = \frac{1}{\sinh2\rho }\,
 \partial_\rho\bigl(\sinh2\rho\,\partial_\rho\bigr),
\end{equation}
where $\rho$ is the radial coordinate, $\chi$ is the rescaled winding
field, and the binding potential
$\mathcal U$ determines the backreaction on the metric, dilaton, and
Kalb--Ramond fields. The asymptotic mass squared of the thermal scalar is given by
$\ell^2 m^2 = b^2-1$, which saturates the Breitenlohner--Freedman bound \cite{Breitenlohner:1982jf} when $b = 0$. The mass vanishes at $b = 1$ where $\beta$ coincides with the flat-space Hagedorn inverse temperature up to corrections of order $1/k$. Solving \eqref{eqchi} subject to
smoothness at the origin and asymptotically $\mathrm{AdS}_3$ boundary
conditions at fixed temperature yields the following main results.

  \paragraph{Exact analytic solution at $\bm{b=1}$.}
At the flat-space Hagedorn temperature, the 
equations \eqref{eqchi} admit an exact closed-form solution,
\begin{equation}
 \chi = \frac{1}{\sqrt{2}}\sech^2\rho, \qquad
 \mathcal{U} = -\frac{1}{2}\sech^2\rho.
 \label{eq:intro-star}
\end{equation}
Although the winding mode is asymptotically massless and the confining
potential of thermal $\mathrm{AdS}_3$ cancels, the $\mathcal O(1/k)$
backreaction of the metric and Kalb--Ramond field induces an
$\mathcal O(1)$ attractive potential $\mathcal U < 0$ that binds an AdS-scale star. With the thermal and spatial circles held
fixed at infinity, the condensate extends the radial coordinate beyond
the center of thermal $\mathrm{AdS}_3$ to a shifted origin,
where the spatial circle closes smoothly while the thermal circle
shrinks to a smaller value. Remarkably, this analytic solution
reproduces the numerical results obtained from a semiclassical analysis of the string worldsheet in \cite{Agia:2023skp}.

\paragraph{Solution structure at generic $\bm b$.}
At generic values of $b$, both nodeless and multinode solutions exist. Compatibility with smoothness at the origin and the NS-NS generalization of the Brown--Henneaux boundary conditions \cite{Brown:1986nw,Detournay:2024lhz} restricts regular string stars to $b\ge 1$, strictly below the $\mathrm{AdS}_3$ Hagedorn temperature. For $0<b<1$, the winding scalar has negative mass squared above the Breitenlohner--Freedman bound, but its backreaction induces a growing correction to the  metric that violates the Brown--Henneaux falloffs.  The exact solution \eqref{eq:intro-star} has no interior zeros and we refer to such solutions as nodeless string stars. We continue this branch of solutions analytically near $b=1$ and numerically to lower and higher temperatures. We also find an infinite discrete family of nodal string stars labeled by the number $n$ of interior zeros of $\chi$.

\paragraph{Thermodynamics and phase structure.}
At leading order in $1/k$, both the energy above thermal
$\mathrm{AdS}_3$ and the entropy are determined by the integrated
winding density $\eta$
\begin{equation}
\begin{aligned}
 S &= \beta_H(E_\star - E_{\mathrm{AdS}}),
 \qquad  E_\star - E_{\mathrm{AdS}} = \frac{\eta}{4kG_N},  \qquad \eta = 2\int_0^\infty \sinh(2\rho)\,\chi^2\,d\rho,
\end{aligned}
\label{intro:winding-density}
\end{equation}
where $G_N$ is the three-dimensional Newton constant. The nodeless string star ($n = 0$)
has negative specific heat, whereas on radially excited branches ($n\ge 1$) the specific heat changes smoothly from positive to negative values 
upon cooling. In particular, the minimum excitation energy for the $n$-th branch scales as $E_{n,\min} - E_{\mathrm{AdS}} \propto n^2/(kG_N)$ in the large-$n$ limit.

Exchanging the thermal and spatial cycles of the boundary torus maps thermal winding condensates near the flat-space Hagedorn inverse temperature $\beta\simeq 4\pi \sqrt{\alpha'}$ directly onto spatial winding condensates on Euclidean BTZ black holes at low temperatures $\beta  \simeq \pi k\sqrt{\alpha'}$. At these temperatures, the BTZ horizon shrinks to the string scale and spatial winding modes become light \cite{Berkooz:2007fe,Rangamani:2007fz}. The thermal and spatial winding condensates raise the free energy slightly above that of thermal AdS$_3$ and Euclidean BTZ backgrounds, respectively. Comparing all competing saddles across the inverse Hawking--Page temperature $\beta_{\mathrm{HP}} = 2\pi\ell$ then determines the canonical phase structure. For $\beta < \beta_{\mathrm{HP}}$, the nonrotating BTZ black hole dominates over both thermal $\mathrm{AdS}_3$ and the string star, with free energies satisfying $\mathcal F_{\mathrm{BTZ}} < \mathcal F_{\mathrm{AdS}} < \mathcal F_\star$. Whereas for $\beta > \beta_{\mathrm{HP}}$, thermal $\mathrm{AdS}_3$ dominates over the BTZ black hole and its spatial winding condensate with $\mathcal F_{\mathrm{AdS}} < \mathcal F_{\mathrm{BTZ}} < \mathcal F_{\mathrm{BTZ+winding}}$.
In a follow-up paper \cite{Apolo:WIP}, we will show that both winding condensates can be numerically extrapolated to the Hawking--Page temperature at finite $k$, suggesting the existence of a single continuous family of Euclidean saddles.

In the high-temperature regime where
$\mathcal F_{\mathrm{BTZ}} < \mathcal F_{\mathrm{AdS}} < \mathcal F_\star$,
analyzing the one-loop fluctuations around the string star
reveals that a scaling perturbation is a negative mode of the Euclidean
action, signaling that the string star is an unstable saddle that
mediates nonperturbative decay. Moreover, thermal $\mathrm{AdS}_3$ and
the string star are connected by a one-parameter family of off-shell
configurations as illustrated in Figure~\ref{fig:star-off-shell}. This picture suggests that overheated thermal
$\mathrm{AdS}_3$ can decay by tunneling through the intermediate string
star to nucleate a BTZ black hole. 

The paper is organized as follows. In Section~\ref{sec:effaction}, we
derive the two-dimensional effective action of a winding string. In Section~\ref{sec:largek}, we consider nonrotating string stars at large-$k$ and find analytic and numeric solutions for certain values of the temperature. There, we also show the existence of a negative mode in the quadratic action of fluctuations. We study the thermodynamics of the string stars in Section~\ref{sec:thermo} and describe the (in)stability of these solutions in the canonical and microcanonical ensembles. In Section~\ref{sec:hp-btz}, we compare string stars to nonrotating BTZ black holes, construct additional spatial winding condensates, and discuss the possible role of string stars in the decay of thermal AdS$_3$. Appendix \ref{app:matchingWS} details the matching of our analytic solution to the numeric solution obtained in \cite{Agia:2023skp}.

\section{The effective action of a winding string}
\label{sec:effaction}

In this section we derive the effective action of a string winding along the thermal cycle of Euclidean AdS$_3$ with pure NS-NS flux. We will show that near the Hagedorn temperature, the winding string is described by a two-dimensional effective field theory of a massive scalar field coupled to gravity and the NS-NS fields. The mass of the winding string is determined from the string spectrum on AdS$_3$ and guarantees that modes with winding greater than one decouple near the Hagedorn temperature.

\subsection{The gravitational action}

Let us consider the NS sector of ten-dimensional supergravity reduced on $S^3 \times T^4$. In the string frame, the Euclidean action is given by
\eq{ \label{eq:3daction}
I_3 = -\frac{1}{2\kappa_0^2}\int d^3 x \sqrt{g_3}\,e^{-2\Phi_3}\bigg(R_3 + 4\ell^{-2}  +4(\partial \Phi_3)^2 - \frac{1}{12}H^2 \bigg),
}
where $H = dB_3$, $\ell$ is the scale of AdS, and $\kappa_0$ is related to Newton's constant and the asymptotic value of the dilaton by
\eq{
\kappa_0^2 e^{2\Phi_0} = 8\pi G_N,
}
where $\Phi_0$ denotes the asymptotic value of the dilaton. The equations of motion admit thermal AdS$_3$ solutions
\begin{equation}
\begin{aligned}
d s_3^2&=\ell^2d\rho^2+\cosh^2\rho\,d\tau^2 +\ell^2\sinh^2\rho\,d\varphi^2,  \qquad \Phi_3=\Phi_0, \\
 B_3&=i\ell\sinh^2\rho\,d\tau\wedge d\varphi,
\end{aligned}
\label{eq:bg}
\end{equation}
where $\tau \sim \tau+\beta$ is the thermal circle, $\varphi\sim \varphi+2\pi$ is the spatial circle, and $\Phi_0$ is a constant.

We are interested in the action reduced along the thermal circle $\tau$ (of size $\beta$). Let us assume the background fields are independent of the $\tau$ coordinate and parametrize the metric and Kalb--Ramond field by
\eqsp{ \label{eq:reduction}
 d s_3^2 & = e^{2\sigma}(d\tau+A_id x^i)^2 + g_{ij}d x^id x^j, \qquad  x^i  =(\rho,\varphi), \\
 B_3 & = B + \bar A\wedge d\tau,  \hspace{100pt}\,\, \bar A_i= (B_3)_{i0}.
}
In addition, we write the three-dimensional dilaton in terms of a two-dimensional one $\Phi$ as 
\eq{
\Phi_3 = \Phi + \frac{\sigma}{2}. \label{eq:dilaton}
}
Performing the dimensional reduction, the resulting two-dimensional action is given by
\eq{\label{gravity2d}
I_2 = -\frac{\beta}{2\kappa_0^2}\int d^2x\sqrt g\,e^{-2\Phi}\bigg(
   R +4\ell^{-2} - (\partial\sigma)^2+4(\partial\Phi)^2
 -\frac14e^{2\sigma}F^2-\frac14e^{-2\sigma}\bar F^2  \bigg),
}
where $F = d A$ and $\bar F = d\bar A$ are the field strengths of the Kaluza-Klein potentials.

\subsection{The winding string action}

The canonical partition function of a gas of non-interacting strings diverges above the Hagedorn temperature $1/\beta_H$ due to the exponential growth of string states. As we approach this limiting temperature, the critical behavior of the partition function is dominated by highly excited long strings with masses $M \alpha'^{1/2} \gg 1$. Equivalently, this
behavior can be described by the effective theory of a complex
scalar field in one fewer spacetime dimension, known as the
thermal scalar, which describes strings winding once around the
Euclidean time circle
\cite{Sathiapalan:1986db,Kogan:1987jd,Atick:1988si,Horowitz:1997jc}.
In this section, we follow \cite{Mertens:2013pza,Mertens:2015ola}
to derive the effective action of the winding string and show
that its mass agrees with the semiclassical string spectrum on
thermal AdS$_3$.

The action of the winding string can be obtained by T-dualizing the thermal circle. In the T-dual frame the size of the thermal circle is $\tilde\beta = 4\pi^2\alpha'/\beta$ and the background fields are given via Buscher's rules by \cite{Buscher:1987sk,Buscher:1987qj}
\eq{
\begin{aligned}
 d \tilde s_3^2 & = e^{-2\sigma}(d\tilde\tau - \bar A_i d x^i)^2 + g_{ij}d x^id x^j,
 \qquad   \widetilde\Phi_3  =\Phi - \frac{\sigma}{2} - \log\frac{\beta}{2\pi\sqrt{\alpha'}}, \\
 \tilde B_3 & = B + A \wedge \bar A - A\wedge d \tilde\tau.
\end{aligned}
 \label{eq:Tdual}
}
This implies, in particular, that $\tilde g_3^{00} = e^{2\sigma} + \bar A_i \bar A^i$ and $\tilde g_3^{0i} = \bar A^i$. In this frame, the action of the closed string tachyon to leading order in $\alpha'$ reads
\begin{equation}
	\tilde I_T = \frac{1}{2} \int d^3 \tilde x  \sqrt{\tilde g_3}  \,e^{-2\tilde\Phi_3} \big( \, |\partial T|^2 +m_0^2 |T|^2 \big), \qquad m_0^2 = -\frac{4}{\alpha'}.
\end{equation}
By expanding the tachyon in Fourier modes along the thermal circle $T = \sum_n T_n e^{2\pi i n \tilde \tau/ \tilde\beta}$ we obtain the action of the $n$-th momentum mode
\eqa{
I_n = \frac{ \beta}{2} \int d^2 x
	\sqrt{g}\,e^{-2 \Phi} \bigg[
		& \big| \big(\partial^i + i n q \, \tilde g_3^{0i} \big) T_n \big|^2
		+ \bigg(m_0^2 + \frac{n^2 q^2}{ \tilde g_{3,00}} \bigg) |T_n|^2 \bigg], \qquad q = \frac{\beta}{2\pi\alpha'}.
}
Finally, we perform the inverse T-duality to obtain the action of the winding string  in the original frame
\eqa{
 I_w = \frac{\beta}{2}\int d^2x\sqrt{g}\,e^{-2\Phi} \Big(  \,|\mathcal D \chi_w|^2 + (m_0^2 + w^2 q^2 e^{2\sigma})|\chi_w|^2\Big),
 \label{eq:winding-action}
}
where T-duality maps $(n, T_n) \mapsto (w, \chi_w)$ and $\mathcal D_i = \nabla_i + i w q \bar A_i$ is a covariant derivative.\footnote{Note that $\mathcal D_i^* = \nabla_i - (i w \beta/2\pi\alpha') \bar A_i$ even though $\bar A$ is purely imaginary for thermal AdS$_3$.} The effective mass of the winding mode $\chi_w$ is a functional of the fields $\sigma$ and $\bar A$ that is  given by
\begin{equation}
	m^2 = m_0^2 +  \frac{w^2\beta^2}{4\pi^2\alpha'^2} \big(e^{2\sigma} + \bar A^i \bar A_i\big). \label{eq:mass_def}
\end{equation}
In particular, on the thermal $\mrm{AdS}_3$ background \eqref{eq:bg} the effective mass reduces to
\begin{equation}
	m^2_{\mrm{AdS}_3} = m_0^2 +  \frac{w^2\beta^2}{4\pi^2\alpha'^2}.
\label{eq:winding-mass-on-ads}
\end{equation}
We see that the background does not produce a confining potential which allows a condensate to extend over the AdS scale \cite{Berkooz:2007fe,Mertens:2014nca}. A stringy derivation of this mass is given in the next section and is consistent with the fact that this mode corresponds to a long string representation of the underlying $\mrm{SL}(2,\mathbb{R})$ algebra.

\subsection{The mass of the winding mode}

The mass of winding modes can be obtained from spectrally flowed representations of the $\mrm{SL}(2,\mathbb{R})$ algebra \cite{Maldacena:2000hw}. At the classical level, solutions that wind along the spatial or thermal circles of AdS$_3$ can be derived from nonwinding ones by the shift of coordinates
\eq{
X^+ \mapsto X^+ + w_L z^+, \qquad  X^- \mapsto X^- + w_R z^-,
}
where $X^\pm = -i \tau / \ell \pm \varphi$ are the target space coordinates, $z^\pm = \sigma^0 \pm \sigma^1$ are the worldsheet coordinates, and $(w_L, w_R)$ satisfy
\eqa{
\textrm{spatial circle:}& \quad w_L = w_R = w,\\
\textrm{thermal circle:}& \quad w_L = - w_R =  \frac{i w \beta}{2\pi \ell}. \label{thermal}
}
This shift of coordinates is equivalent to a spectral flow transformation of the $\mrm{SL}(2,\mathbb{R})$ algebra that generates flowed representations whose (worldsheet) stress tensor zero modes satisfy
\eqa{
\hat L_0 &= -\frac{j(j-1)}{k-2} + N + h_{int} - w_L \ell E_L - \frac{k}{4} w_L^2, \\
\hat{\bar L}_0 &= -\frac{j(j-1)}{k-2} + \bar N + \bar h_{int} - w_R \ell E_R - \frac{k}{4} w_R^2,
}
where $k = \ell^2/\alpha'$, $j$ labels the representation, $(E_L, E_R)$ are the energies of the unflowed representation,  $(N, \bar N)$ are its excitation levels, and $(h_{int}, \bar h_{int})$ are the conformal weights of the internal CFT.
 
For strings winding along the thermal circle \eqref{thermal}, the Virasoro constraints yield
\eqa{
\hat L_0 &= -\frac{j(j-1)}{k-2} + N + h_{int} -  \frac{i w \beta}{2\pi} E_L + \frac{w^2 \beta^2 }{16\pi^2\alpha'} = 1, \\
 \hat {\bar L}_0 &= -\frac{j(j-1)}{k-2}  + \bar N + \bar h_{int} + \frac{i w \beta}{2\pi} E_R  + \frac{w^2 \beta^2 }{16\pi^2\alpha'} = 1.
}
In the simplest case where $N = \bar N = h_{int} = \bar h_{int} = E_L = E_R = 0$, the Virasoro constraints are satisfied provided that
\eq{
-\frac{j(j-1)}{k-2} + \frac{w^2 \beta^2 }{16\pi^2 \alpha'} = 1.\label{feq}
} 
The mass of the winding mode is related to the Casimir of the $\textrm{SL}(2,\mathbb{R})$ representation via 
\eq{\label{eq:mass_string}
\ell^2 m^2 = 4j(j-1) =  4(k-2)\Big(  \frac{w^2 \beta^2 }{16\pi^2 \alpha'}  - 1\Big).
}
This expression agrees with the one obtained in \cite{Mertens:2014nca} and reduces to the semiclassical expression \eqref{eq:winding-mass-on-ads} derived in the previous section when $k$ is large
\begin{equation}
m^2|_{k\to\infty} \approx - \frac{4}{\alpha'} +  \frac{w^2 \beta^2}{4\pi^2 \alpha'^2}.
\label{mlargek0}
\end{equation}
 
The mass squared becomes negative when the inverse temperature satisfies $|w|\beta < 4\pi \sqrt{\alpha'}$. This does not correspond to an instability in AdS$_3$ provided that the mass satisfies the Breitenlohner-Freedman (BF) bound $\ell^2 m^2 \ge -1$. Rewriting the mass to make the instability manifest we obtain
\eq{
\ell^2 m^2 = -1 + \frac{k-2}{4\pi^2\alpha'} \big( w^2 \beta^2 - \beta_H^2 \big) ,
\label{eq:string-mass}
}
where $\beta_H$ is the inverse Hagedorn temperature defined by \cite{Berkooz:2007fe,Mertens:2014nca}
\begin{equation}
\beta_H^2 = 4\pi^2 \alpha' \bigg(4 - \frac{1}{k-2}\bigg).
\label{eq:hagedorn}
\end{equation}
At the Hagedorn temperature the mass of the $w = 1$  mode saturates the BF bound. This is analogous to the tachyon instability in flat space where the bound is simply $m^2 \ge 0$. 

Near the Hagedorn temperature, it is convenient to use the following parametrization
\begin{equation}
	\beta^2 = \beta_H^2 + \frac{4\pi^2\alpha'}{k}  b^2, 
    \label{eq:near-hagedorn-b}
\end{equation}
where $b$ is a parameter of $\mathcal O(k^0)$. This guarantees that in the large-$k$ limit, the mass \eqref{eq:mass_string} of the winding modes becomes
\begin{equation}
	\ell^2 m^2|_{k\to\infty} \approx  -1 + w^2 b^2 + (4k-9)(w^2-1).
\end{equation}
We see that near the Hagedorn temperature where $b$ is of $\order{k^0}$, the mass of the $w = 1$ mode is also of $\mathcal O(k^0)$, while the masses of higher winding modes are of $\mathcal O(k)$. As a result, higher winding modes decouple in the semiclassical limit and it is safe to truncate the effective action to the first winding mode. At $b=0$, the temperature reaches the AdS$_3$ Hagedorn temperature and the mass saturates the BF bound. Interestingly, at $b=1$ and large $k$, the temperature approaches the flat-space Hagedorn temperature where
\eq{ \label{eq:flat-Hagedorn}
\beta\big|_{b=1} = \beta_*
\big(1+\mathcal O(1/k^2)\big), \qquad
\beta_* = 4\pi\sqrt{\alpha'},
}
and the mass saturates the stability bound in flat space.

\subsection{The effective action}

The effective action which describes a winding string near the Hagedorn temperature contains the gravity sector \eqref{gravity2d} obtained from dimensional reduction and the winding string sector \eqref{eq:winding-action}. We treat this combined theory as an effective model, with the gravitational couplings inherited from the ten-dimensional reduction and the winding mass fixed by the bosonic-string spectrum on AdS$_3$. To leading order in $\alpha'$, the action reads
\eqsp{
I &= \frac{\beta}{2}\int d^2x\sqrt{g}\,e^{-2\Phi} \bigg[ -\frac{1}{\kappa_0^2}\bigg(
   R +4\ell^{-2} - (\partial\sigma)^2+4(\partial\Phi)^2
 -\frac14e^{2\sigma}F^2-\frac14e^{-2\sigma}\bar F^2  \bigg)  \\
   & \hspace{104pt} +  |\mathcal D \chi_1|^2 + \bigg(m_0^2 +   \frac{ \beta^2}{4\pi^2\alpha'^2} e^{2\sigma} \bigg)|\chi_1|^2 \bigg],
 \label{eq:action}
}
where $\chi_1$ denotes the $w=1$ mode. In contrast with flat space, the  effective action features an additional gauge field $\bar A$ originating from the three-dimensional Kalb--Ramond field that couples non-trivially to the winding string and affects its effective mass \eqref{eq:mass_def}. Note that the first line of the effective action originates from the dimensional reduction of the three-dimensional theory. As a result, the presence of $\chi_1$ does not affect the dictionary between the two and three-dimensional background fields given in \eqref{eq:reduction} and \eqref{eq:dilaton}.

The equations of motion of the effective action are given by 
\begin{subequations}\label{eq:covariant-eom}
\begin{align}
2\nabla^2\Phi - 4(\nabla\Phi)^2 &=- 4 \ell^{-2}-\frac14e^{2\sigma}F^2 -\frac14e^{-2\sigma}\bar F^2 +\kappa_0^2\left(m_0^2+q^2e^{2\sigma}\right)|\chi_1|^2, \label{eq:dilaton-eom}\\
\begin{split}
R_{ij}+2\nabla_i\nabla_j\Phi
&=\partial_i\sigma\partial_j\sigma +\frac12e^{2\sigma}F_{ik}F_j{}^k +\frac12e^{-2\sigma}\bar F_{ik}\bar F_j{}^k\\
&\hspace{6mm} + \frac{\kappa_0^2}{2} \big( \mathcal D_i \chi_1 \mathcal D_j^* \chi_1^*  +  \mathcal D_j \chi_1 \mathcal D_i^* \chi_1^* \big),
\end{split}\label{eq:metric-eom}\\
e^{2\Phi} \mathcal D_i \big( e^{-2\Phi} \mathcal D^i \chi_1 \big) &=  \big(m_0^2 + q^2 e^{2\sigma}\big) \chi_1, \label{eq:scalar-eom}\\
\nabla^2\sigma-2\nabla_i\Phi\nabla^i\sigma &=\kappa_0^2q^2e^{2\sigma}|\chi_1|^2 +\frac14e^{2\sigma}F^2-\frac{1}{4} e^{-2\sigma}\bar F^2, \label{eq:radion-eom}\\ 
e^{2\Phi}\nabla_i\left(e^{-2\Phi-2\sigma}\bar F^{ij}\right) &= i q \kappa_0^2 \bigl( \chi_1 \mathcal D^*{}^j \chi_1^* - \chi_1^* \mathcal D^j \chi_1 \bigr)  \label{eq:ns-gauge-eom}\\
\nabla_i\left(e^{-2\Phi+2\sigma}F^{ij}\right)&=0. \label{eq:kk-gauge-eom}
\end{align}
\end{subequations}
In what follows we will solve these equations asymptotically and extract universal properties of a winding string near the Hagedorn temperature. 

\section{String stars at large $k$} \label{sec:largek}

In this section we consider the backreaction of a winding string on thermal AdS$_3$. We first write down the equations of motion in the large-$k$ limit and find asymptotic solutions for temperatures close to the Hagedorn temperature. We show that compatibility with the Brown--Henneaux boundary conditions requires the inverse temperature to satisfy $\beta^2 \ge \beta_H^2 + 4 \pi^2 \alpha'/k$. When this bound is saturated, we find an analytic and regular solution to the equations of motion that is compatible with the asymptotic expansion. For other values of the temperature we provide numerical evidence that the asymptotic solutions can be continued to the interior.

\subsection{The equations of motion}

The background solution to the equations of motion (EOM) with $\chi_1  = 0$ is taken to be thermal AdS$_3$ \eqref{eq:bg}, which corresponds to the two-dimensional background fields
\eqsp{
ds^2 = \ell^2( d\rho^2 + \sinh^2 \rho \, d\varphi^2), \qquad A_i = 0, \qquad \sigma = \log(\cosh\rho), \\
B_{ij} = 0, \qquad \bar A = - i \ell \sinh^2 \rho \, d\varphi, \qquad \Phi = \Phi_0 - \frac{1}{2} \log(\cosh\rho).  \label{eq:2d_background}
}
In order to study the backreaction of $\chi_1$ on these fields, we work in the following gauge
\eq{
A_\rho = \bar A_\rho = 0, \qquad g_{\rho \varphi} = 0, \qquad g_{\rho \rho} = \ell^2, \qquad B_{\rho\varphi} = 0,
}
which is compatible with the Fefferman-Graham gauge in three dimensions.

We would like to identify the appropriate parameter for the perturbative expansion of the EOM. One requirement is that the interaction between the gravitational fields and $\chi_1$ is dominant in the perturbative expansion. There are multiple sources for such interactions, as can be seen from the action \eqref{eq:action}. In particular, near the Hagedorn temperature, the effective mass \eqref{eq:mass_def} of the winding string becomes
\eqa{
\ell^2 m^2|_{k \to \infty}  & \approx -(1-b^2) + (4k - 1 + b^2) \,\delta (e^{2\sigma } + \bar A^2),
}
where $\delta (e^{2\sigma } + \bar A^2)$ denotes the perturbation of the background fields above their thermal AdS$_3$ values \eqref{eq:2d_background}. We see that the interaction scales linearly with $k$. Thus, for the interaction to be of the same order as the mass and the kinetic terms of $\chi_1$, we choose the following expansion of $\chi_1$ and $\sigma$
\begin{subequations}\label{eq:phidef}
\eq{
\chi_1 = \frac{1}{k \kappa_0} \chi, \qquad \sigma = \log\Big(\cosh\rho + \frac{1}{k} \phi_1\Big), \label{kscaling}
}
where we have included a factor of $\kappa_0$ to account for the relative coefficient between the gravitational and winding string parts of the action. A consistent expansion of the equations of motion then requires, to leading order in $1/k$,
\eqsp{
\bar A_\varphi &= - i \ell \sinh^2\rho  - \frac{2 i \ell}{k} \phi_2,  \qquad \qquad \,\,\,\,\, g_{\varphi\varphi} = \ell^2 \sinh^2\rho  + \frac{2\ell^2}{k} \phi_3 ,  \\
\Phi &= \Phi_0 - \frac{1}{2} \log\Bigl(\cosh\rho + \frac{1}{k} \phi_4\Bigr),  \qquad A_\varphi = \frac{2\ell}{k} \phi_5. \label{phidef}
}
\end{subequations}
The powers of $k$ in the expansions of $\bar A_\varphi$ and $g_{\varphi\varphi}$ guarantee that the interaction term is of the same order as the rest of the EOM. Furthermore, while most of the fields contribute to the EOM, some of them may be consistently set to zero. In particular, perturbations of $A$ do not backreact on any of the other fields to leading order in the large-$k$ expansion and can be safely set to zero such that
\eq{
\phi_5 = 0.
}

Let us consider perturbations that preserve the rotational symmetry of the background fields, i.e.~perturbations that are independent of the $\varphi$ coordinate. In this case, $\chi$ is real and the equations of motion of $\phi_i$ can be written to leading order in $1/k$ as
\begin{subequations} \label{eq:large-k-phi}
\small
\eqa{
\!\!\!\! \mathcal E_1 \! &\equiv \! \phi_1'' + \ssinh^{-1}\,\big( \ssinh\,\ttanh\,\phi_4' + \phi_3' - 4 \phi_2' + \ccosh^{-1}\, \phi_1'\big) + \big(2 + \ttanh^2 \big)\, \phi_1 + 2 \ttanh^{-1}\,\ssinh^{-1}\, \phi_3   - \ttanh^2\,\phi_4 - 4 \ccosh^3\, \chi^2 = 0 \label{eq:large-k-phi1} \\
\!\!\!\!  \mathcal E_2 \!&\equiv \! \phi_2'' + \ssinh \, \big(\phi_4' - 2 \phi_1' \big) - \ttanh^{-1} \,\phi_3' - \big(\ttanh^{-1} + \ttanh\big)\,\phi_2' - \ssinh\,\ttanh\, \big(\phi_4 - 2 \phi_1\big) + 2 \ttanh^{-2} \,\phi_3 - 4\ssinh^2\,\ccosh^2\, \chi^2 = 0   \label{eq:large-k-phi2} \\
\!\!\!\!  \mathcal E_3 \!&\equiv \! \phi_3'' - \ttanh \, \big[4 \phi_2' + \big(\ssinh^{-2} + \ttanh^{-2} \big)\, \phi_3' - \ccosh \,\phi_4'\big] +\ssinh \,\ttanh \, \big(4\phi_1  - \phi_4\big) + 2 \ttanh^{-2} \, \phi_3  - 4 \ssinh^4 \, \chi^2 = 0  \label{eq:large-k-phi3} \\
\!\!\!\!  \mathcal E_4 \!&\equiv \! \phi_4'' + \ssinh^{-1}\,(\ccosh\, \phi_4' + \phi_3' + 4 \phi_2') - 2(\phi_4 +2 \phi_1 + 3 \ttanh^{-1} \,\ssinh^{-1}\,\phi_3) + 4 \ccosh\, \ssinh^2\,\chi^2 = 0  \label{eq:large-k-phi4}
}
\end{subequations}
where primes denote derivatives with respect to the radial coordinate $\rho$ and we defined $(\ssinh, \, \ccosh, \,\ttanh) = (\sinh\rho, \,\cosh\rho, \,\tanh\rho)$ for convenience. The perturbations $\phi_i$ must also satisfy the radial constraint equation 
{\small
\eq{
\mathcal{C}\equiv \ttanh \,\phi_1' - \ssinh^{-1}\,(2 \phi_2' + \phi_3') - \big(\ttanh^{-1} + \ttanh \big)\, \phi_4' + \big(1 + \ccosh^{-2} \big)\, \phi_1 + 4 \ttanh^{-1}\,\ssinh^{-1}\,\phi_3  + \big(1 + \ttanh^2 \big)\, \phi_4 = 0.   \label{eq:C}
}
}%
Note that only derivatives of $\phi_2$ enter these equations, except for the equation of motion of $\chi$ that we discuss next. This means that when $\chi = 0$, the shift $\phi_2 \to \phi_2 + \text{constant}$ is a symmetry of the equations of motion. This is nothing but the residual gauge symmetry of $\bar A$ that survives under the axisymmetric restriction.

On the other hand, the equation of motion of $\chi$ \eqref{eq:scalar-eom} is given in the large-$k$ limit by
\eq{
\mathcal L \chi = (b^2 - 1 + 8 \mathcal U)\, \chi, \qquad \mathcal U = \cosh \rho\, \phi_1 - 2 \phi_2 + \phi_3, 
}
where $\mathcal L = \ell^2\nabla_3^2$ is the dimensionless scalar Laplacian on thermal AdS$_3$ which acts on radial profiles as
\eq{
\mathcal L = \frac{d^2}{d\rho^2}+2\coth2\rho\,\frac{d}{d\rho}.
 \label{eq:radial-operator}
}
The potential $\mathcal U$ is proportional to the perturbation of the $\tilde g_3^{00}$ component of the T-dual metric as can be seen from
\eq{
\tilde g_3^{00} = e^{2\sigma} + \bar A_i \bar A^i \approx 1 + \frac{2}{k} \mathcal U + \mathcal O(1/k^2).
} 
That this perturbation enters \eqref{eq:large-k-chi} is not surprising since $\tilde g_3^{00}$ determines the effective mass of the string via \eqref{eq:mass_def}. Furthermore, we note that the potential $\mathcal U$ satisfies
\eq{
\mathcal L \, \mathcal U = 4 \chi^2 + \cosh\rho\, \mathcal E_1 - 2 \mathcal E_2 + \mathcal E_3,
}
which also follows from the equations of motion of $\tilde g_3^{00}$ in the T-dual frame. As a result, the equation of motion of $\chi$ can be written in closed form as
\begin{subequations} \label{eq:large-k-chi} 
\begin{align}
\mathcal L \chi &= (b^2 - 1 + 8 \mathcal U) \chi,  \label{eq:chi} \\ 
\mathcal L \, \mathcal U &= 4 \chi^2. \label{eq:U}
\end{align}
\end{subequations}
Note that these equations are invariant under the $\mathbb Z_2$ transformation $(\chi, \mathcal U) \to (-\chi, \mathcal U)$. However, since the backreaction on the background fields depends on $\chi^2$, the perturbations $\phi_i$ and the thermodynamic properties of the condensate are independent of the sign of $\chi$. 
 
The solution to the equations of motion \eqref{eq:large-k-chi} determines the perturbations $\phi_i$ up to constants determined by boundary conditions. Indeed, from \eqref{eq:large-k-phi} and \eqref{eq:C} we obtain
\begin{subequations} 
\begin{align}
  0 &=c_{\rho}^2\mathcal E_3+c_{\rho}s_{\rho}^2\mathcal E_4
     = \bigg[c_\rho^2s_\rho^2 \bigg({\phi_3\over s_\rho^2}+{\phi_4\over c_\rho}\bigg)'\,\bigg]' , \label{eq:C-a}
    \\
  0 &= \tfrac{s_{\rho}}{c_{\rho}^2}\mathcal E_1+\tfrac{1}{s_{\rho}}\mathcal E_4+\tfrac{2}{s_{\rho}c_{\rho}^2}\mathcal C
  = \bigg[{1\over s_\rho c_\rho} \bigg({s^2_\rho\over c_\rho}\phi_1+c_\rho\phi_4 \bigg)'\, \bigg]'  - \big(1-3t_{\rho}^2\big)\bigg({\phi_3\over s_\rho^2}+{\phi_4\over c_\rho}\bigg)' , \label{eq:C-b}
       \\
    0 &=s_\rho\mathcal C
   =\left(\mathcal U-\frac{\phi_1+\phi_4}{c_\rho}\right)'
      -2s_\rho^2\bigg(\frac{\phi_3}{s_\rho^2}+\frac{\phi_4}{c_\rho}\bigg)'. \label{eq:C-c}
\end{align}
\end{subequations}
Integrating the right hand side of these equations yields the most general solution to the perturbations $\phi_i$ in terms of $\mathcal U$, 
\begin{align} \label{reconstruction}
  \begin{pmatrix}\phi_1\\\phi_2\\\phi_3\\\phi_4\end{pmatrix}
 =
\begin{pmatrix}
 c_\rho C_1+s_\rho C_4\\
\tfrac12(C_1+C_2)+\tfrac12s_\rho^2(C_1+C_3) +c_\rho s_\rho C_4\\
 s_\rho^2 C_3+c_\rho s_\rho C_4\\
s_\rho C_4 -  c_\rho  \eta
\end{pmatrix}
 +(\mathcal U+C_2)
\begin{pmatrix}c_\rho^3\\c_\rho^2s_\rho^2\\s_\rho^4\\-c_\rho s_\rho^2\end{pmatrix}.
\end{align}
where $\eta, C_1, C_2, C_3$, and $C_4$ are constants.

\subsection{Asymptotic expansion}

Let us now consider the asymptotic solutions to the equations  of motion. We are interested in solutions with finite energy which requires the fields to fall off fast enough near the asymptotic boundary.  For the three-dimensional background fields, this is guaranteed if the metric satisfies the Brown--Henneaux boundary conditions, fluctuations of the Kalb--Ramond field are of $\mathcal O(1)$, and the dilaton asymptotes to the constant $\Phi_0$ \cite{Detournay:2024lhz}. Consequently, the perturbations of the background fields defined in \eqref{eq:phidef} must satisfy the following boundary conditions
\eq{ \label{eq:Brown--Henneaux}
\phi_1 = \mathcal O(e^{-\rho}), \qquad \phi_2 = \mathcal O(1), \qquad \phi_3 = \mathcal O(1), \qquad \phi_4 = \mathcal O(e^{-\rho}).
}
These boundary conditions are compatible with a constant value of $\mathcal U$ at the asymptotic boundary, namely with $\mathcal U_\infty = \lim_{\rho\to\infty} \mathcal U \ne 0$. However, a nonvanishing $\mathcal U_\infty$ is not compatible with regularity of the background at the origin. This can be seen by integrating \eqref{eq:C-a} and inserting the result into \eqref{eq:C-c}, so that
\begin{equation}\label{eq:fixed-circle-identity}
 (c_\rho s_\rho)^2
    \left(\frac{\phi_3}{s_\rho^2}+\frac{\phi_4}{c_\rho}\right)' =-\phi_3'(0), \qquad \frac{\phi_1}{c_\rho}-\frac{\phi_3}{s_\rho^2} =\mathcal U-\frac{\phi_3'(0)}{c_\rho s_\rho},
\end{equation}
where the integration constants have been fixed by requiring
smoothness of the metric and the Kalb--Ramond field at the
origin, as discussed in the next section.
Using the dictionary \eqref{eq:reduction} and the definition of the $\chi$ and $\phi_i$ fields in \eqref{eq:phidef} we then find
\begin{equation}\label{eq:fixed-circle-ratio}
 \ell^2\frac{g^{(3)}_{\tau\tau}}{g^{(3)}_{\varphi\varphi}}   =\frac{c_\rho^2}{ s_\rho^2} \left[1+\frac{2}{k}\left(\frac{\phi_1}{c_\rho} - \frac{\phi_3}{s_\rho^2}\right) + \mathcal O\big(k^{-2}\big)\right] \quad \xrightarrow[\rho\to\infty]{} \quad  1 + \frac{2}{k}\mathcal U_\infty + \mathcal O\big(k^{-2}\big).
\end{equation}
Thus, the Brown--Henneaux boundary conditions, together with regularity at the origin, lead to $\mathcal U_\infty = 0$ such that, in addition to \eqref{eq:Brown--Henneaux}, we impose
\eq{ \label{Uinfinity}
  \mathcal U = o(1).
}

The boundary condition \eqref{Uinfinity} guarantees that the
backreaction does not change the asymptotic mass squared $m^2=\ell^{-2}(b^2-1)$ of the winding field. For $b>0$, the asymptotic behavior of $\chi$ is given by
\eq{
\chi = \alpha e^{-\Delta_- \rho} + \gamma e^{-\Delta_+ \rho} + \dots, \qquad \Delta_\pm = 1 \pm b, 
\label{eq:chi-source-vev}
} 
where $\gamma$ and $\alpha$ denote the normalizable and non-normalizable modes, respectively. Consequently, the normalizable solution to \eqref{eq:large-k-chi} is given near the asymptotic boundary by
\begin{subequations}\label{eq:chi-u-asymptotic}
\eqa{
\chi &=  \gamma e^{-(1+b) \rho} + \frac{2\gamma\zeta}{1+b}  e^{-(3+b) \rho} + \dots, \label{eq:chi-asymptotic} \\
 \mathcal U &= \zeta e^{-2\rho} + \frac{\gamma^2}{b(1+b)}e^{-2(1+b)\rho} + \dots , \label{eq:u-asympt} 
}
\end{subequations} 
where $\gamma$ and $\zeta$ are constants. Note that the first term in $\mathcal U$ is a solution to the homogeneous equations of motion and that the coefficient $\zeta$ is determined by the nonlinear part of the inhomogeneous equations.\footnote{For $b>2$, the second term in \eqref{eq:u-asympt} is subleading with respect to the first correction to the homogeneous solution, which scales as $e^{-6\rho}$, while for $b=2$ both terms contribute at the same order.} Furthermore, using the boundary conditions \eqref{eq:Brown--Henneaux}, we can reduce the number of integration constants in the general solution \eqref{reconstruction},
\eq{
C_2 = 0, \qquad C_1 = C_3 = -\eta - \frac{\zeta}{2}, \qquad C_4 = \eta + \frac{\zeta}{4},
}
such that the $\phi_i$ become
\begin{subequations}\label{eq:phi_sols}
\begin{align}
\phi_1 &=-\eta e^{-\rho}+\tfrac{\zeta}{4}(s_\rho-2c_\rho)+c_\rho^3 \,\mathcal U  ,\label{eq:phi1}\\
\phi_2 &=-\tfrac12\eta e^{-2\rho}+\tfrac{\zeta}{4}(c_\rho s_\rho-c_\rho^2-s_\rho^2) +c_\rho^2s_\rho^2 \,\mathcal U  , \label{eq:phi2}\\
\phi_3 &=\tfrac12\eta (1-e^{-2\rho})+\tfrac{\zeta}{4}s_\rho(c_\rho-2s_\rho)+s_\rho^4 \,\mathcal U  ,\label{eq:phi3}\\
\phi_4 &=-\eta e^{-\rho}+\tfrac{\zeta}{4}s_\rho-c_\rho s_\rho^2 \, \mathcal U . \label{eq:phi4}
\end{align}
\end{subequations}
We see that the perturbations are determined by three parameters $\gamma$, $\zeta$, and $\eta$ which control the leading order expansions of $\chi$, $\mathcal{U}$, and $\phi_3$, respectively. Furthermore, the source dependent terms are captured by $\mathcal U$, without which the equations above are just the homogeneous solutions to the equations of motion. 

Finally, observe that for $0<b<1$, the expansion of $\mathcal U$ in \eqref{eq:u-asympt} implies that the leading asymptotic behavior of the perturbations $\phi_i$ is given by
\eq{ \label{eq:asymptotic_phi}
\phi_1, - \phi_4 \approx \frac{\gamma^2}{8b(1+b)} e^{(1-2b)\rho} + \dots, \qquad \phi_2, \phi_3 \approx \frac{\gamma^2}{16b(1+b)} e^{2(1-b)\rho} + \dots. 
}
Thus, the solutions \eqref{eq:phi_sols} violate the boundary
conditions \eqref{eq:Brown--Henneaux} when $0<b<1$. However, the backreaction of the winding condensate violates the
Brown--Henneaux falloffs only at subleading order in the radial
expansion. Indeed, the $e^{2(1-b)\rho}$ falloffs in \eqref{eq:asymptotic_phi} are subleading compared to the background NS-NS fields and leave their asymptotic values unchanged. 
Interestingly, these terms cancel at leading order in the $1/k$ expansion of the energy \eqref{eq:string-star-energy} and yield a finite answer. 
It is known that suitable relaxations of the Brown--Henneaux
boundary conditions can preserve both copies of the Virasoro
algebra with the standard Brown--Henneaux central charge
\cite{Henneaux:2002wm,Du:2024tlu}. This suggests that a common set of relaxed boundary conditions preserving the same asymptotic symmetry algebra may accommodate a smooth continuation of the string star across $b=1$.  For the remainder of the paper, we will mainly focus on the case with 
\begin{equation}
   b \ge 1.
\end{equation}
Whether the solutions on either side of $b=1$ can be interpreted as thermal saddles of the same boundary CFT is a question we hope to return to in future work \cite{Apolo:WIP}.

\subsection{Near-origin expansion}

Let us now consider the solution to the equations of motion near the origin of coordinates. We first note that for the thermal AdS$_3$ background, a smooth metric and Kalb--Ramond field near the origin at $\rho = 0$ requires
\eq{
\ell^{-2}g_{\varphi\varphi}\big|_{\chi = 0, \, \rho \to 0} = \rho^2 + \mathcal O(\rho^4), \qquad i \ell^{-1}\bar A_\varphi\big|_{\chi = 0,\, \rho \to 0} = f \rho^2 + \mathcal O(\rho^4),
}
where $f$ is a constant determined by the equations of motion. For a string star, the origin of coordinates can be shifted to a value $\rho_0$ such that smoothness of the deformed background fields requires instead
\eqsp{\label{eq:origin-expansion}
 \ell^{-2}g_{\varphi\varphi}  &=s_\rho^2+\tfrac2k\phi_3(\rho) \,\, \xrightarrow[\rho\to\rho_0]{} \,\, \phantom{f} (\rho - \rho_0 )^2 + \mathcal O\big( (\rho - \rho_0 )^4\big), \\ 
 i\ell^{-1}\bar A_\varphi &=s_\rho^2+\tfrac2k\phi_2(\rho)  \,\, \xrightarrow[\rho\to\rho_0]{} \,\,  f (\rho - \rho_0 )^2 + \mathcal O\big( (\rho - \rho_0 )^4\big).  
}
Note that $\rho_0\propto 1/k$ since the shift of the origin is due to the $\mathcal O(1/k)$ perturbations. We can compare the expansion above to that of \eqref{eq:phi3} and \eqref{eq:phi2} which, for small values of $\rho$, yields
\eqsp{\label{eq:origin-identities}
\phi_3 &= \bigl(\eta+\tfrac14 \zeta\bigr)\rho -\bigl(\eta+\tfrac12\zeta\bigr)\rho^2+s_\rho^4 \, \mathcal U+O(\rho^3),\\
\phi_2 &=-\tfrac12\bigl(\eta+\tfrac12\zeta\bigr) +\bigl(\eta+\tfrac14 \zeta\bigr)\rho -\bigl(\eta + \tfrac12 \zeta\bigr)\rho^2+c_\rho^2s_\rho^2 \, \mathcal U+O(\rho^3).
}
Matching the smoothness conditions \eqref{eq:origin-expansion} to the near-origin expansion \eqref{eq:origin-identities} requires $\mathcal U = \mathcal O(1)$ together with
\eq{\label{eq:origin-constants}
\eta = -\frac{1}{2}\zeta,\qquad \rho_0 = \frac{1}{4k}\zeta+ \mathcal O(1/k^{2}), \qquad f = 1 + \frac{2}{k} \mathcal U(0) + \mathcal O(1/k^2). 
}
As a result, the perturbations $\phi_i$ are given by
\eqsp{\label{eq:phis}
\phi_1 &=  -\tfrac{\zeta}{4}s_\rho +  c_\rho^3\,\mathcal U , \qquad \quad \phi_2 =  -\tfrac{\zeta}{4} c_\rho s_\rho  + c_\rho^2 s_\rho^2  \,\mathcal U ,\\
\phi_3 &= -\tfrac{\zeta}{4}c_\rho s_\rho   + s_\rho^4 \,\mathcal U , \qquad \phi_4 =  -\tfrac{\zeta}{4}s_\rho  + \tfrac{\zeta}{2}c_\rho - c_\rho s_\rho^2 \,\mathcal U ,
}
and the full system of equations is solved once $\chi$ and $\mathcal U$ are known.

The remaining task is to solve the coupled system of differential equations \eqref{eq:large-k-chi} 
with boundary data
\begin{align}
 \gamma=  \lim_{\rho\to\infty} e^{(1+b)\rho}  \chi,\qquad \zeta &  = \lim_{\rho\to\infty} e^{2\rho} \, \mathcal U. \label{eq:boundary-data}
\end{align}
Note that the sign of $\zeta$ is fixed by the equations of motion and the smoothness conditions. In order to see this, it is useful to write \eqref{eq:U} as $\partial_{\rho}(\sinh2\rho \,\partial_{\rho} \, \mathcal U) = 4  \sinh2\rho \,\chi^2$. Since $\sinh2\rho \, \partial_{\rho}\,\mathcal U$ vanishes at the origin and tends to $- \zeta$ at infinity, we obtain the integrated winding density
\begin{equation}
 \eta=-\frac{\zeta}{2} =2\int_0^\infty \sinh2\rho \, \chi^2\,d\rho. \label{eq:winding-density}
\end{equation}
Thus, $\eta>0$ and $\zeta<0$ for a nonvanishing real condensate.

It is instructive to compare our equations with the string star equations in flat space with vanishing NS-NS flux \cite{Horowitz:1997jc,Chen:2021dsw}. Following \cite{Chen:2021dsw}, we write the proper radius of the
thermal circle as $\beta e^{\varphi(r)}/(2\pi)$ where $\varphi$ measures the fractional change in the radius. To linear order in $\varphi$, the
mass squared of the winding mode then shifts by a term proportional to $\varphi/\alpha'$. For a rotationally symmetric condensate $\chi$ in two spatial dimensions,
eq.~(2.8) of \cite{Chen:2021dsw} reads
\begin{equation}
 \nabla^2\varphi
 =\frac{1}{r}\partial_r\bigl(r\partial_r\varphi\bigr)
 =\frac{\kappa}{2\alpha'}\chi^2 ,
 \label{eq:flat-hp-radion}
\end{equation}
where $\kappa=8$ for the bosonic string.
Regularity at the origin then implies that $r\partial_r\varphi$
approaches a positive constant at large $r$ for any nonzero
localized condensate. Hence $\varphi$ grows logarithmically and
cannot satisfy the boundary condition $\varphi(\infty)=0$.
In AdS$_3$, the exponential growth of $\sinh(2\rho)$ in the Laplacian allows for $\mathcal U = \zeta e^{-2\rho} + \dots$. The AdS
curvature thus removes the infrared obstruction to constructing string stars in two spatial dimensions.

\subsection{Analytic solution at $b=1$} \label{se:analytic}

An analytic solution to the equations of motion can be obtained when $b = 1$, i.e.~when the inverse temperature satisfies
\eq{
\beta^2 = \beta_H^2 +  \frac{4\pi^2 \alpha'}{k}.
}
In this case, the equations of motion \eqref{eq:chi} and \eqref{eq:U} can be combined into 
\begin{align}   \label{eq:combined_eq}
 \mathcal L\big(\sqrt{2} \, \mathcal U \pm \chi \big) = \pm 4\sqrt{2} \chi \big( \sqrt{2}\,\mathcal U \pm \chi\big).
\end{align}
Multiplying by $\sinh2\rho\,(\sqrt{2}\,\mathcal U \pm \chi)$ and integrating by parts then gives 
\begin{equation*}
\int_0^\infty \sinh2\rho  \left[\bigl(\partial_\rho(\sqrt2\, \mathcal U \pm \chi)\bigr)^2 \pm 4 \sqrt2\chi( \sqrt2\, \mathcal U \pm \chi)^2\right]d\rho =  \frac{1}{2} \left[\sinh2\rho \, \partial_\rho (\sqrt2\, \mathcal U \pm \chi)^2 \right]_{0^+}^{\infty} = 0,
\end{equation*}
where the right hand side follows from the fact that the boundary term is $\mathcal O(\rho^2)$ at the origin and $\mathcal O(e^{-2\rho})$ at infinity. This differential equation admits several solutions distinguished by the number of nodes or zeros in their radial profiles. Increasing the number of nodes increases the entropy and energy of the solution but, as shown in the next section, keeps the free energy fixed to leading order in $1/k$. 

We are interested in the ground state solution to the equations of motion, i.e.~the solution with zero nodes. The ground state solution is obtained by letting $|\chi|=-\sqrt{2}\,\mathcal U$ whereupon the equations of motion reduce to 
\begin{equation}\label{eq:b1-direct-reduction}
 \mathcal U''+2\coth(2\rho)\,\mathcal U'=8\mathcal U^2.
\end{equation}
Without loss of generality, we choose the positive sign for $\chi$ such that the regular solution to the equations of motion is given by
\eq{
    \mathcal U = -\frac{1}{2}  \sech^2\rho, \qquad \chi = \frac{1}{\sqrt{2}}\sech^2\rho .  \label{eq:exactb1}
}
Once $\chi$ and $\mathcal U$ are known, the constants $\gamma$ and $\zeta$ are determined via
\eq{
\gamma=  \lim_{\rho\to\infty} e^{2\rho}  \chi=  2\sqrt{2},\qquad \zeta  = \lim_{\rho\to\infty} e^{2\rho}\, \mathcal U=-2,
}
and the perturbations $\phi_i$ satisfy 
\begin{equation}\label{eq:b1-perturbations}
\begin{aligned}
 \phi_1&=-\tfrac12 e^{-\rho},&
 \phi_2&=\tfrac14(1-e^{-2\rho}),\\
 \phi_3&=\tfrac14(1-e^{-2\rho})+\tfrac{1}{2} \tanh^2\rho,&
 \qquad \phi_4&=-\tfrac{1}{2} e^{-\rho} -  \tfrac{1}{2} \sech\rho.
\end{aligned}
\end{equation}
Using the relation between three and two-dimensional variables in \eqref{eq:reduction} and \eqref{eq:dilaton} as well as the definition of the perturbations in \eqref{eq:phidef}, we find that the three-dimensional string-frame metric, Kalb--Ramond field, and dilaton are given to leading order in $1/k$ by 
\eq{\label{eq:b1-string-frame}
\begin{aligned}
 & \hspace{26pt} ds_{\star}^{2} = \ell^{2}d\rho^{2} +\left(\cosh^{2}\rho-\tfrac{1}{k} e^{-\rho}\cosh\rho \right)d\tau^{2} \\
 & \hspace{90pt} +\ell^{2}\left[ \sinh^{2}\rho+\tfrac{1}{k} \left( e^{-\rho}\sinh\rho +\tanh^{2}\rho\right) \right]d\varphi^{2},  \\[2pt]
B_{\star} &= i \ell \left( \sinh^2\rho + \tfrac{1}{k} e^{-\rho}\sinh\rho \right) d\tau \wedge d\varphi, \qquad e^{2\Phi_{\star}} = e^{2\Phi_0}\big( 1 + \tfrac{1}{2k} \sech^2\rho\big). 
\end{aligned}
} 

Let us now comment on some of the properties of the string star at $b = 1$. First, we note that the spatial circle of thermal AdS$_3$ closes at $\rho=0$. In contrast, expanding the $g_{\varphi\varphi}$ component of the metric in \eqref{eq:b1-string-frame} about $\rho = 0$ gives
\begin{equation}
 \ell^{-2}g_{\varphi\varphi}
 =\rho^2+\frac{\rho}{k}
 + \mathcal O\!\left(\rho^4,\frac{\rho^3}{k},\frac{1}{k^2}\right).
 \label{eq:b1-angular-small-rho}
\end{equation}
The truncated expression has a simple zero at $\rho=0$, so that the circumference would vanish
as $\sqrt{\rho}$, in contrast with the double zero required by a smooth center. The apparent
singularity arises from using \eqref{eq:b1-angular-small-rho} at
$\rho=\mathcal O(1/k)$ where both terms are of the same $\mathcal O(1/k^2)$ as the omitted corrections.  To see this more explicitly, it is convenient to use the distance
$\ell(\rho-\rho_0)$ from the center where
$\rho_0=-1/(2k) + \mathcal O(k^{-2})$ according to \eqref{eq:origin-constants}. 
The metric in \eqref{eq:b1-string-frame} can then be written to leading order in $1/k$ as
\begin{align}
\begin{aligned}
 ds_\star^2 \big|_{\rho\, \simeq\, \mathcal O(1/k)}= \, &\ell^2d\rho^2+
 \left(1-\tfrac{1}{k}\right)\cosh^2(\rho-\rho_0)\,d\tau^2\\
 &+\ell^2\sinh^2(\rho-\rho_0)
 \left[1-\tfrac{1}{k}\tanh^2(\rho-\rho_0)\right]d\varphi^2,
\end{aligned}
\end{align}
and the circle at $\rho=0$ lies at a proper distance
$\ell|\rho_0|$ from the center with circumference
\begin{align}
 2\pi\sqrt{g_{\varphi\varphi}} \big|_{\rho = 0} =  
 2\pi\ell|\rho_0|+ \mathcal O(\ell|\rho_0|^3)
 =\frac{\pi\ell}{k} + \mathcal O(\ell/k^2).
\end{align}
With $\rho$ normalized at the boundary by the Brown--Henneaux boundary conditions,
the winding condensate opens up the spatial circle at the would-be
origin of thermal AdS$_3$. The range of $\rho$ is then extended to $\rho_0<0$ where the circle closes smoothly, preserving the same topology as the thermal AdS$_3$ background. Note that the thermal circle of the string star also shrinks compared to thermal AdS$_3$
\begin{align}
 \sqrt{g_{\tau\tau}} \big|_{\rho = 0} 
 =1-{1\over 2k}+\mathcal{O}({1/ k^2}).
\end{align}
The slight opening-up of the spatial circle and shrinking of the thermal circle at $\rho=0$ suggest that the string star can arise as an intermediate saddle for the topological transition between thermal AdS$_3$ and BTZ.

\begin{figure}[!htbp]
 \centering
 \resizebox{.98\textwidth}{!}{\includegraphics{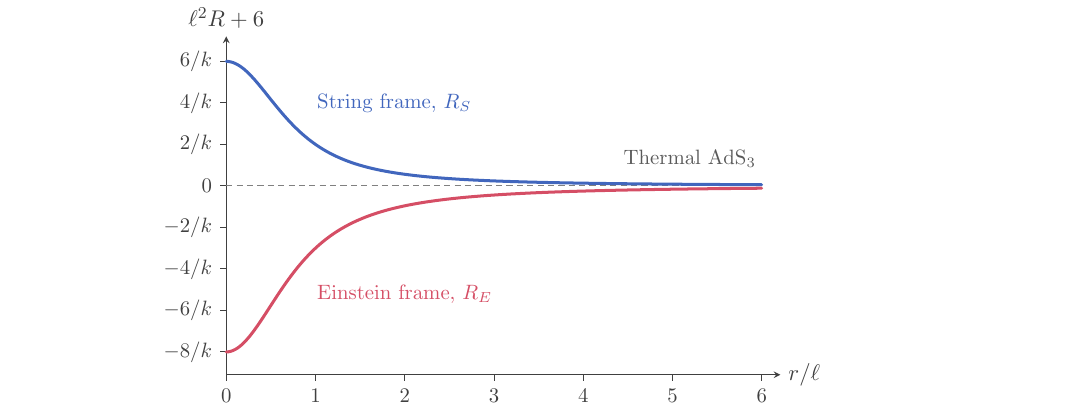}}
 \caption{Corrections to the Ricci scalar in the string and Einstein frames for the $b=1$ string star.
 The corrections to $\ell^2 R$ are of order $1/k$ and hence remain subleading at large $k$
 compared to the thermal AdS$_3$ background value $\ell^2 R=-6$.}
 \label{fig:ricci}
\end{figure}

In the Einstein frame where $g^{(E)}_{\mu\nu} = e^{-4(\Phi_3 - \Phi_0)} g_{\mu\nu}$, the background fields simplify significantly in terms of $r=\ell\,\bigl(\sinh\rho+e^{-\rho}/(2k)\bigr)$ so that 
\eq{
\begin{gathered}
ds_{\star,E}^{2} =\left(h -\tfrac{2}{k}\right)d\tau^{2} + h^{-1} {dr^{2}}  +r^{2}d\varphi^{2}, \\
B_{\star} = i \ell^{-1} r^2 d\tau \wedge d\varphi, \qquad e^{2\Phi_{\star}} = e^{2\Phi_0} \bigg( 1 + \frac{1}{2kh} \bigg),
\end{gathered} \qquad h = 1 + \frac{r^2}{\ell^2},
}
expressions that are manifestly smooth at the origin $r = 0$. In these coordinates, the effect of the condensate is to shift the dilaton and the $g_{\tau\tau}$ component of the metric. Furthermore, the Ricci scalars in the string and Einstein frames read
\eq{
\ell^2 R_S = -6 +  \frac{2(2+h)}{kh^2} + \mathcal O(1/k^2), \qquad \ell^2 R_E = -6 - \frac{4(1+h)}{k h^2} + \mathcal O(1/k^2).
}
Figure~\ref{fig:ricci} shows how the two Ricci scalars deviate from the thermal AdS$_3$ value.

Finally, we note that \eqref{eq:exactb1} also gives an analytic expression for the numerical solution found in \cite{Agia:2023skp} using the semiclassical worldsheet beta functions. As shown in Appendix \ref{app:matchingWS}, the momentum space worldsheet equations of \cite{Agia:2023skp} reproduce our position space supergravity equation \eqref{eq:b1-direct-reduction} after an appropriate normalization.

\subsection{String stars at lower and higher temperatures} \label{se:analytic-low-temp}
Let us now consider analytic and numeric string star solutions at lower and higher temperatures where the parameter $b$ is deformed away from one.

\subsubsection*{Analytic solution near $b = 1$}

When the temperature is slightly away from the flat-space Hagedorn value \eqref{eq:flat-Hagedorn} so that $b = 1 + \epsilon/2$ with $0 < |\epsilon| \ll 1$, we can use the results of the previous section to obtain an analytic solution to the equations of motion that is valid to leading order in $\epsilon$. To this end, let us parametrize $\chi$ and $\mathcal U$ as
\eq{
   \chi=\frac{f}{\sqrt{2}} + \epsilon \, x + \mathcal O(\epsilon^2),\qquad  \mathcal U=-\frac{f}{2} + \epsilon \, u + \mathcal O(\epsilon^2), \qquad f =\sech^2 \rho,
 \label{eq:nearoneprofiles}
}
such that, to leading order in $\epsilon$, the equations of motion \eqref{eq:large-k-chi} become
\begin{equation}
 (\mathcal L+4f)x-4\sqrt{2}f\,u = \frac{f}{\sqrt{2}},\qquad \mathcal L u=4\sqrt{2}f\,x. \label{eq:temperaturelinear}
\end{equation}
The coupling terms have a common factor of $f$, so the linear combinations $x+\sqrt{2}u$ and $x-u/\sqrt{2}$ obey
\begin{equation}
 (\mathcal L-4f)(x+\sqrt{2}u)=\frac{f}{\sqrt{2}},\qquad
 (\mathcal L+8f)(x-u/\sqrt{2})=\frac{f}{\sqrt{2}}.
\end{equation}
We look for solutions to these equations that are regular at the origin and vanish at infinity. In terms of $z=\tanh^2\rho$, the regular homogeneous solutions to these equations are proportional to $H_{-1}(z)$ and $H_{2}(z)$ where
\begin{equation}
H_a(z) = \frac{\sqrt{a\pi^2}}{\sin \sqrt{a\pi^2}} \,  {}_2F_1 \big(\sqrt{a},-\sqrt{a};1;z \big) ,\qquad H_a(1) = 1. \label{eq:temperatureH}
\end{equation}
Adding the constant particular solutions and imposing the conditions at infinity then gives
\begin{equation}
x=\frac{H_{-1}-H_{2}}{12\sqrt{2}},\qquad u=\frac{2H_{-1}+H_{2}-3}{24}. \label{eq:temperatureprofiles}
\end{equation}

The asymptotic behavior of the string star can be determined by noting that as $z = 1 - f\to1$, the function $H_a(z)$ behaves as
\begin{equation}
 H_a(1-f) = 1 + a f\bigl[-\log f+K_a\bigr]+ \mathcal O(f^2\log f), 
\end{equation}
where $K_a$ is given in terms of the digamma function $\psi$ by
\eq{ \label{eq:Ka-def}
K_a = 1+2\psi(1)-\psi(1+\sqrt{a})-\psi(1-\sqrt{a}) = 1 + 2 \sum_{n=1}^\infty \frac{a}{n(n^2-a)}.
}
and we used the series representation $\psi(1+z)-\psi(1)=\sum_{n=1}^\infty \tfrac{z}{n(n+z)}$. Using the expansion \eqref{eq:nearoneprofiles} and the definition of the boundary data in \eqref{eq:boundary-data} we thus find
\begin{subequations}
\eqa{ 
 \eta &= -\frac{\zeta}{2} = 1 + \frac{K_{-1} - K_{2}}{6}\,\epsilon + \mathcal O(\epsilon^2), \label{eq:pert-eta}\\
 \gamma  &=2\sqrt{2}+\frac{1}{\sqrt{2}}\biggl( \log 4- \frac{K_{-1}+2K_{2}}{3} \bigg)\epsilon + \mathcal O(\epsilon^2).
}
\end{subequations}
We see that the integrated winding density $\eta$ increases as we cool away from the flat-space Hagedorn temperature, increasing both the energy and the entropy of the string star as shown in Section \ref{sec:thermo}. We also note that the linear coefficients match the numerical results found in \cite{Agia:2023skp}. In this work, the authors use the linear coefficients to extrapolate the $b=1$ solution towards the AdS Hagedorn temperature at $b = 0$. However, in the $0<b<1$ regime, the solution appears to depend nonlinearly on $\beta$, as evidenced by the numerical analysis below, see e.g.~the $\eta$ values in Figure~\ref{fig:lower-temperature-amplitudes}. Therefore, a fully numerical treatment should be more reliable than linear extrapolation as we approach the Hagedorn temperature.

\subsubsection*{Numerical solutions for $b > 0$}

We can numerically continue the analytic solution \eqref{eq:exactb1} to both lower and higher temperatures. First, note that at fixed $b$, \eqref{eq:near-hagedorn-b} gives
\begin{equation}
 \frac{\beta-\beta_*}{\beta_*}=\frac{b^2-1}{8k}+\mathcal O(k^{-2}),
\end{equation}
such that the flat-space Hagedorn inverse temperature \eqref{eq:flat-Hagedorn} corresponds to $b=1$, while the one in AdS$_3$ \eqref{eq:hagedorn} corresponds to $b=0$. For $b > 1$, the asymptotic mass term in \eqref{eq:chi} becomes positive. A bound state solution thus
requires a potential well deep enough to make the effective mass squared $b^2-1+8\mathcal U$ negative deep in the interior.

On the other hand, for $0<b<1$ the asymptotic mass squared is negative but above the BF bound.
In this regime, both of the $\chi$ modes in \eqref{eq:chi-source-vev} decay and in principle we should consider a general solution with both the $\alpha$ and $\gamma$ modes. 
However, the inclusion of a nonzero $\alpha$ mode would lead to a divergent integrated winding density $\eta$, as defined in \eqref{eq:winding-density}.
Even more seriously, using the equations of motion one can show that the backreactions become larger than the AdS$_3$ background itself.
To maintain finiteness of $\eta$ and the energy of the backreacted solution,
we continue to set the coefficient $\alpha = 0$, focusing only on the faster decaying mode parametrized by $\gamma$.
As shown in \eqref{eq:asymptotic_phi}, the solution with $0<b<1$ violates the Brown--Henneaux boundary conditions. Nevertheless, the equations of motion remain well-defined and we can continue the solutions from $b=1$ to either $b>1$ or $0<b<1$. For convenience, we measure the radial coordinate from the smooth origin,
\eq{
\medhat\rho=\rho-\rho_0,
}
where the shift $\rho_0=\mathcal O(1/k)$ is defined in \eqref{eq:origin-constants}.
Note that at leading order in $1/k$, the equations of motion have the same form in $\medhat\rho$.

At each fixed $b$ we solve the coupled equations \eqref{eq:large-k-chi}
for $\chi$ and $\mathcal U$, imposing regularity at $\medhat\rho=0$
and the asymptotic boundary conditions.
The equations of motion and boundary conditions are structurally similar to those of the flat space string star \cite{Chen:2021dsw},
so the shooting method used there also applies here.
More specifically, in the two-sided shooting calculation, we adjust the center values and tail amplitudes until the
fields and their first derivatives agree at a common radius $\medhat\rho$,
\begin{equation}
 \left.(\chi,\chi',\mathcal U,\mathcal U')_{\rm IR}\right|_{\medhat\rho}
 =\left.(\chi,\chi',\mathcal U,\mathcal U')_{\rm UV}\right|_{\medhat\rho}.
 \label{eq:genericmatching}
\end{equation}
Alternatively, since \eqref{eq:large-k-chi} is a standard boundary value problem, there are various other numerical methods that are suitable for solving it.
Let us first rewrite the leading asymptotic falloffs in \eqref{eq:chi-u-asymptotic} as
\eq{
\chi' \sim -(1+b)\,\chi, \qquad \mathcal U' \sim -2\mathcal U,
\qquad \medhat\rho\to\infty.
\label{eq:mixed-boundary-falloff-conditions}
}
This eliminates the dependence on the unknown constants $\gamma$ and $\zeta$.
Using the equations of motion, we can further improve these relations to
\begin{equation}
\begin{aligned}
\chi' &= -(1+b)\,\chi - \frac{4\mathcal U\chi}{1+b} + \mathcal O(e^{-(3+b+2d)\medhat\rho}), \\
\mathcal U' &= -2\mathcal U - \frac{2\chi^2}{1+b} + \mathcal O(e^{-(4+2d)\medhat\rho}),
\qquad d = \min(b,1).
\end{aligned}
\end{equation}
These are the asymptotic boundary conditions supplied to the numerical solver.
In fact, in most cases the linear relations \eqref{eq:mixed-boundary-falloff-conditions} are already good enough as the error terms are exponentially suppressed at large $\medhat\rho$.
In the interior, regularity simply requires $\chi' = \mathcal U' = 0$ at $\medhat\rho = 0$.
The solver then discretizes the equations and optimizes for a solution that satisfies the boundary conditions.\footnote{
We impose the boundary conditions given above in two independent numerical calculations:
collocation with \texttt{scipy.integrate.solve\_bvp} in Python
and the finite element method with \texttt{NDSolve[..., Method -> "FiniteElement"]} in Mathematica.
The two methods give consistent results~\cite{HPAdS3Numerics}.
}

\begin{figure}[!htbp]
 \centering
 \resizebox{.98\textwidth}{!}{\includegraphics{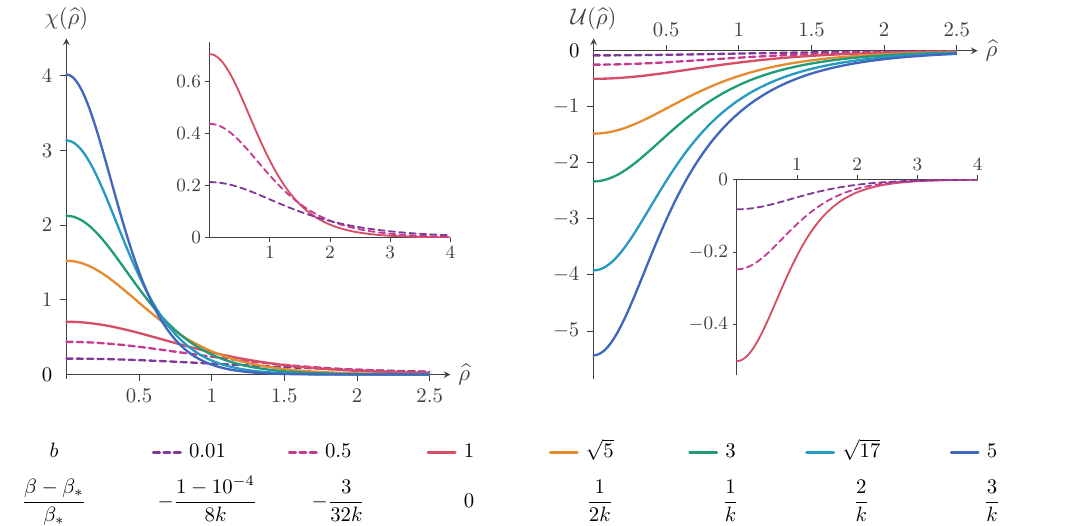}}
 \caption{The winding field $\chi(\protect\medhat\rho)$ and potential $\mathcal U(\protect\medhat\rho)$ for the nodeless branch of solutions at different values of $(\beta-\beta_*)/\beta_*$, where $\beta_*$ is the Hagedorn inverse temperature in flat space. The red curves correspond to the analytic solution at $b=1$. The dashed curves correspond to solutions with $0<b<1$ and we zoom into these solutions in the insets.}
 \label{fig:genericb}
\end{figure}

In each method we increase or decrease $b$ in steps from $b=1$, using the preceding solution to seed the next solve.
The profiles obtained by all these methods agree at various values of $b$. Figure~\ref{fig:genericb} shows the resulting profiles along the nodeless solution. We observe that as the condensate cools,
the central peak grows, the winding profile narrows, and the binding well deepens. The code and data needed to reproduce the numerical results presented
in this section can be found in~\cite{HPAdS3Numerics}.

\begin{figure}[!htbp]
 \centering
 \resizebox{.98\textwidth}{!}{\includegraphics{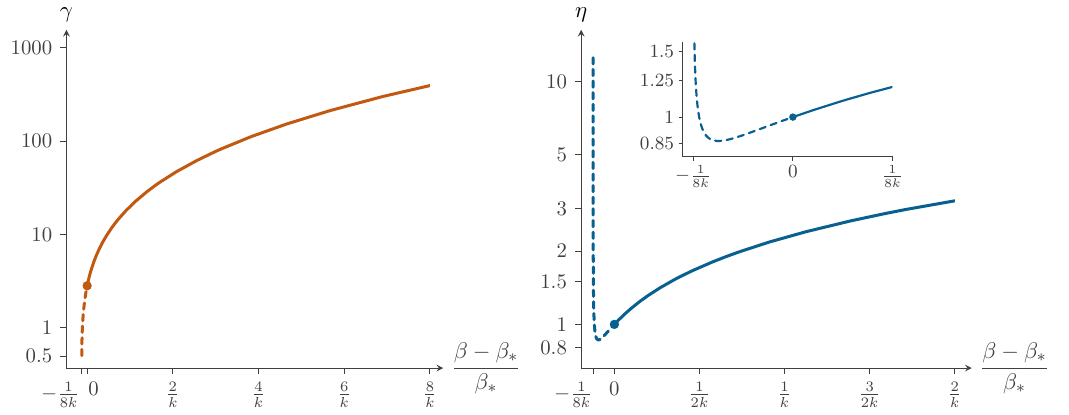}}
 \caption{The asymptotic coefficient $\gamma$ of $\chi$ (left) and the integrated winding density $\eta$ (right) for nodeless string stars as functions of $(\beta-\beta_*)/\beta_*$, with the vertical axes shown on a logarithmic scale. The dots mark the exact solution at $b=1$ where $\beta = \beta_* + \mathcal O(1/k)$ and $(\gamma,\eta)=(2\sqrt{2},1)$, while the dashed curves correspond to solutions with $0<b<1$. The inset shows the region near $\beta_*$.}
 \label{fig:lower-temperature-amplitudes}
\end{figure}

Above a critical value of $b$, the coefficient $\eta$ measuring the integrated winding density \eqref{eq:winding-density} grows when the temperature is lowered, see Figure~\ref{fig:lower-temperature-amplitudes}. As we will show in Section~\ref{sec:thermo}, both the energy and entropy are proportional to $\eta$, which grow as the temperature cools in the region $b>1$ or equivalently $\beta>\beta_*$. On continuing towards higher temperatures, $\eta$ reaches a minimum near the critical value $b_c=0.503$ and then grows as $b\to0^+$. 
The specific heat $C\propto -\beta\, d\eta/d\beta$ also changes sign at $b_c$, being negative for $b>b_c$ and positive for $b<b_c$.

\begin{figure}[!htbp]
 \centering
 \resizebox{.98\textwidth}{!}{\includegraphics{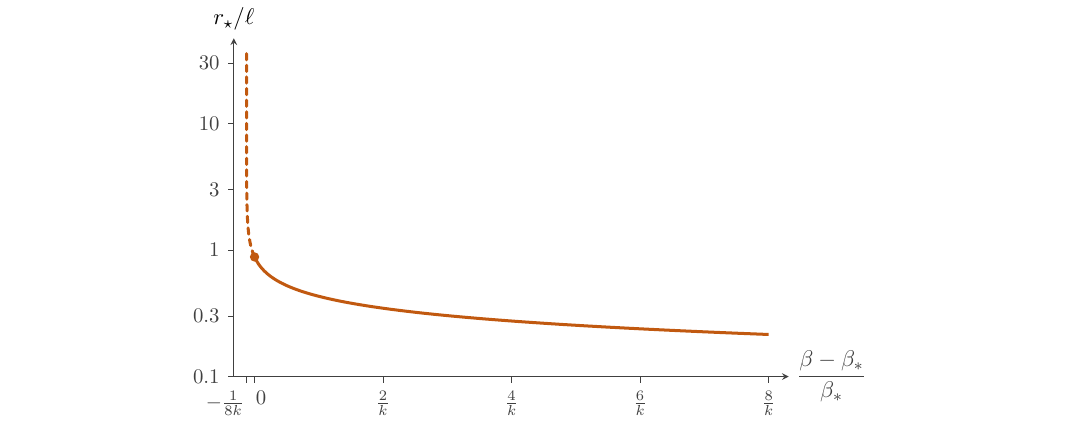}}
 \caption{The size $r_{\star}$ of the winding field as a function of $(\beta-\beta_*)/\beta_*$, with the vertical axis shown on a logarithmic scale. The solid dot marks the exact solution at $b=1$ while the dashed curve corresponds to $0<b<1$.}
 \label{fig:half-radius}
\end{figure}

To measure the size of the solution, we define the radius
$r_{\star}$ such that
\begin{equation}
{\displaystyle\int_{0}^{r_{\star}/\ell}  \sinh 2\medhat\rho \, \chi^2 d\medhat\rho}
     =\frac12 {\displaystyle\int_0^{\infty}  \sinh 2\medhat\rho\,\chi^2 d\medhat\rho} .
\end{equation}
For the $b=1$ solution, we find
\eq{ \label{eq:size-b1-star}
r_{\star} = \ell \log\,\big(1+\sqrt{2}\big),
}
which is of the same order as the AdS scale. As shown in Figure~\ref{fig:half-radius}, the size $r_{\star}$ decreases along with the temperature and becomes more and more concentrated towards the origin as in Figure~\ref{fig:genericb}.
In contrast, the size grows rapidly as it heats up towards the Hagedorn temperature.

\subsubsection*{Numerical solutions with additional nodes}

We have been focusing on the nodeless branch of solutions for which $\chi(\medhat\rho)$ is strictly positive (or equivalently, negative).
The equations of motion also admit solutions with nodes where $\chi(\medhat\rho)$ changes sign.
For fixed $\mathcal U$, \eqref{eq:chi} is a radial Schr\"odinger equation where the nodeless solution corresponds to the ground state and the solutions with nodes correspond to excited states.
The main difference from an ordinary Schr\"odinger problem is that
the potential $\mathcal U$ is itself determined by $\chi$ through \eqref{eq:U}.

\begin{figure}[!htbp]
 \centering
 \resizebox{.98\textwidth}{!}{\includegraphics{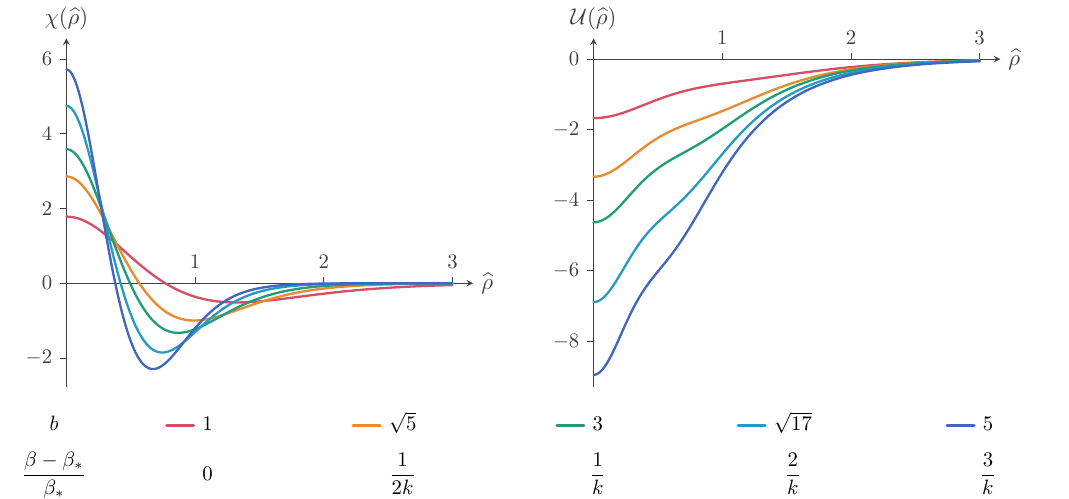}}
 \caption{Winding field $\chi(\protect\medhat\rho)$ (left) and potential $\mathcal U(\protect\medhat\rho)$ (right)
 for the one-node condensate at the same values of $b\geq1$ as in Figure~\ref{fig:genericb}.
 Although $\chi$ changes sign, $\mathcal U$ increases monotonically to zero since its source is proportional to $\chi^2$.}
 \label{fig:nodal-profiles}
\end{figure}

To find a numerical solution with one radial node, we need only seed the numerical solver at $b=1$ with the simple Gaussian profiles,
\begin{equation}
 \chi_{\rm seed}(\medhat\rho)=(1-2\medhat\rho^2)\,e^{-\medhat\rho^2},
\qquad
 \mathcal U_{\rm seed}(\medhat\rho)=-e^{-\medhat\rho^2},
\end{equation}
where this off-shell $\chi_{\rm seed}(\medhat\rho)$ is engineered to have a node at $\medhat\rho=1/\sqrt{2}$.
At $b=1$ the solver then converges to an on-shell configuration with a node at $\medhat\rho\simeq0.769$, corresponding to the red curve in Figure~\ref{fig:nodal-profiles}.
The integrated winding density \eqref{eq:winding-density} is $\eta\simeq7.73$,
compared with $\eta=1$ for the nodeless solution at the same temperature.
As we shall see in the next section, the one-node solution thus has higher energy and entropy than the nodeless one.

As we lower the temperature along the one-node condensate, the node moves towards the origin
and the potential well deepens, as shown in Figure~\ref{fig:nodal-profiles}.
This behavior is similar to that of the nodeless condensate shown in Figure~\ref{fig:genericb}, where the potential well also deepens as the temperature is lowered.

\subsection{Radial fluctuations and the negative mode}
\label{sec:radial-negative-mode}

We would like to understand the stability of the string star under fluctuations of the winding condensate. 
In flat space, rescaling the winding profile yields a negative direction
of the Euclidean action \cite{Chen:2021dsw}.
For our analytic string star solution at $b=1$, we can go further and count the negative
modes in the radial sector by diagonalizing the quadratic action
relative to that of thermal AdS$_3$. This allows us to establish the uniqueness of the rescaling negative mode and, as we will see in Section~\ref{sec:canonical-instability}, to relate it to the negative specific heat of the string star.

We work to leading order in $1/k$ at fixed $\beta$ and NS flux. For an arbitrary real, static $s$-wave fluctuation $\delta\chi$ about the on-shell profile $(\chi,\mathcal U)$, we solve the linearized equation \eqref{eq:large-k-chi} for the response of the binding potential $\delta\mathcal U=-8(-\mathcal L)^{-1}(\chi \delta \chi)$.
Substituting them into the variation of the equations of motion gives the reduced quadratic form, with normalization fixed by reading off the kinetic term in \eqref{eq:action}
\begin{align}
 \delta^2 I_{\rm red}[\delta\chi,\delta\chi] &=\frac{\beta}{8G_N k^2}\langle\delta\chi,\mathcal H_b\,\delta\chi\rangle ,
 \label{eq:radial-second-variation}\\
 \mathcal H_b\,\delta\chi&=(-\mathcal L+b^2-1+8\mathcal U)\delta\chi -64\chi(-\mathcal L)^{-1}(\chi\,\delta\chi),
 \label{eq:radial-winding-hessian}
\end{align}
where $\langle u,v\rangle=\int_0^\infty d\medhat\rho\,
\sinh(2\medhat\rho)\,uv$. At $b=1$, using $f=\sech^2\medhat\rho$ we have
\begin{equation}
 \mathcal H_{\rm AdS}=-\mathcal L,\qquad
 \mathcal H_1=-\mathcal L-4f-32f(-\mathcal L)^{-1}f .
 \label{eq:radial-hessians-b1}
\end{equation}
Since the thermal AdS$_3$ spectrum is positive, we can use it to normalize the fluctuations without changing the number of negative directions. We thus solve the following relative eigenvalue problem
\begin{equation}
 \mathcal H_1\,\delta\chi^{(j)}
 =\lambda_j \mathcal H_{\rm AdS}\delta\chi^{(j)} .
 \label{eq:radial-relative-problem}
\end{equation}
Each $\lambda_j$ is the ratio of the quadratic actions of the star and thermal AdS$_3$ for the same fluctuation. Both sides can be diagonalized simultaneously using the basis solving $-\mathcal L v=4a f v$. As in \eqref{eq:temperatureH}, the solution normalized to unity at the center has boundary value $\sin(\pi\sqrt a)/(\pi\sqrt a)$. Setting it to zero yields $a=j^2$ and the eigenfunction
\begin{equation}
 \delta\chi^{(j)}={}_2F_1(-j,j;1;z),\qquad z=\tanh^2\medhat\rho,\qquad j=1,2,\ldots .
 \label{eq:radial-jacobi}
\end{equation}
The functions $\delta\chi^{(j)}/(1-z)$ form a complete set of Jacobi polynomials with weight $(1-z)\,dz$. Substituting $(-\mathcal L)^{-1}(f\,\delta\chi^{(j)})=\delta\chi^{(j)}/(4j^2)$ into \eqref{eq:radial-hessians-b1} gives
\begin{equation}
 \lambda_j=\left(1-\frac{2}{j^2}\right)
     \left(1+\frac{1}{j^2}\right).
 \label{eq:relative-radial-spectrum}
\end{equation}
Since $\lambda_1=-2$ and $\lambda_j\geq 5/8$ for $j\geq2$, there is exactly one negative mode and no zero mode in this sector. The corresponding negative mode eigenfunction is $\delta\chi=\chi_\star$, which gives $\delta\mathcal U=2\mathcal U_\star$ and hence $\delta\phi_i=2\phi_{i,\star}$ by \eqref{eq:phis}.
This is precisely the tangent to the finite rescaling $(\chi_\star,\phi_{i,\star})\to (\lambda\chi_\star,\lambda^2\phi_{i,\star})$ at $\lambda=1$. In fact, the tangent of rescaling remains a negative eigenmode even away from $b=1$. Using \eqref{eq:large-k-chi} in
\eqref{eq:radial-winding-hessian} we find
\begin{equation}
     \mathcal H_b\chi=16\mathcal U \chi
 =-2(-\mathcal L+b^2-1)\chi .
\end{equation}
The operator in parentheses is the thermal AdS$_3$ Hessian at the same temperature. The relative eigenvalue of the rescaling is therefore $-2$ for any value of $b$.

We can further estimate the lowest eigenvalues in sectors with angular momentum $m$ by replacing $-\mathcal L$ with $-\mathcal L+m^2/\sinh^2\medhat\rho$ in \eqref{eq:large-k-chi}. The lowest mode has profile $\delta\chi=fz^{|m|/2}$ with $\sqrt a=1+|m|/2$. From \eqref{eq:relative-radial-spectrum} we obtain
\eq{
 \lambda_{\min}(m)=
 \left(1-\frac{8}{(2+|m|)^2}\right)
 \left(1+\frac{4}{(2+|m|)^2}\right)
 \geq \frac{13}{81}>0 ,
}
which provides evidence that the spectrum is positive in these sectors. However, the complete treatment of the one-loop spectrum requires retaining all fluctuation modes in \eqref{eq:winding-action} and is beyond the scope of the current work.

For a star with $n$ nodes, we can generalize the rescaling argument above to establish the existence of at least $n+1$ negative modes. Consider independent rescalings of the winding profile on each of the $n+1$ intervals, i.e., $\delta\chi=c_i\chi$ on the
$i$-th interval, with arbitrary constants $c_i$. Since $\chi$
vanishes at each node, these fluctuations are continuous and have
finite quadratic action. Integrating by parts on each interval,
the local contribution to the quadratic form
\eqref{eq:radial-winding-hessian} vanishes by the winding equation
\eqref{eq:large-k-chi} without boundary contributions. For any nonzero fluctuation, the remaining nonlocal contribution is
\eq{
 -64\langle\chi\,\delta\chi,
 (-\mathcal L)^{-1}(\chi\,\delta\chi)\rangle<0
}
since $(-\mathcal L)^{-1}$ is positive definite. All independent rescalings therefore span an $(n+1)$-dimensional subspace on which the quadratic action is negative definite.

\section{String star thermodynamics}
\label{sec:thermo}

In this section, we derive the entropy and energy of string stars for general values of the temperature. We will show that both of these quantities are determined by the asymptotic coefficient of the potential $\mathcal U$ and that they are compatible with the first law of thermodynamics. In particular, we will show that the free energy of string stars exceeds that of thermal AdS$_3$ by order $1/k^2$. We also study the thermodynamic instability of the string star, show that a uniform rescaling of the condensate leads to an instability in the canonical ensemble, and prove local stability in the microcanonical ensemble at $b = 1$. Finally, we describe numerical solutions for string stars with $n$ nodes and estimate the minimum value of their energy at large $n$.

\subsection{Entropy} \label{sec:entropy}

The entropy of the string star can be computed to leading order in the semiclassical approximation by
\eq{ \label{eq:entropy_def}
S = \big( 1 - \beta \partial_\beta \big) \log \mathcal Z \approx -\big( 1 - \beta \partial_\beta \big)\, I_{\textrm{on-shell}},
}
where $\mathcal Z$ is the gravitational path integral and $I_{\mathrm{on-shell}}$ is the Euclidean action \eqref{eq:action} evaluated on shell. There are two possible types of contributions to \eqref{eq:entropy_def}: terms that originate from derivatives acting on the fields and terms that originate from derivatives acting on explicit factors of $\beta$. The former ultimately vanish due to the equations of motion while the latter yield
\eqa{
S &= \frac{\beta}{2} \int_\Sigma d^2x \sqrt{g} \, e^{-2\Phi} \bigg[ \frac{\beta^2}{2\pi^2\alpha'^2} e^{2\sigma}   |\chi_1|^2 + \frac{i\beta}{2\pi\alpha'} \bar A^i \big( \chi_1 \mathcal D^*_i \chi_1^* - \chi_1^* \mathcal D_i \chi_1 \big) \bigg].
}
Using the equations of motion \eqref{eq:radion-eom} -- \eqref{eq:kk-gauge-eom}, it is not difficult to show that the integrand is a total derivative such that the entropy is determined entirely by the asymptotic behavior of the background fields
\eqa{
S &= \frac{\beta}{2\kappa_0^2} \int_\Sigma d^2x \sqrt{g} \, \nabla_i K^i =  \frac{\beta}{2\kappa_0^2} \int_{\partial \Sigma} dx  \sqrt{\gamma_\partial} \, n_i K^i,
}
where $\gamma_\partial$ denotes the induced metric at the asymptotic boundary $\partial \Sigma$, $n_i =  \sqrt{g_{\rho\rho}} \,\delta^{\rho}_{i}$ is the outward-pointing normal vector, and $K^i$ is given by
\eq{\label{eq:K-def}
K^i = 2e^{-2\Phi} \nabla^i \sigma + e^{-2\Phi -2\sigma} \bar F^{ij} \bar A_j - e^{-2\Phi+2\sigma} F^{ij} A_j. 
}

\begin{figure}[!htbp]
 \centering
 \resizebox{.98\textwidth}{!}{\includegraphics{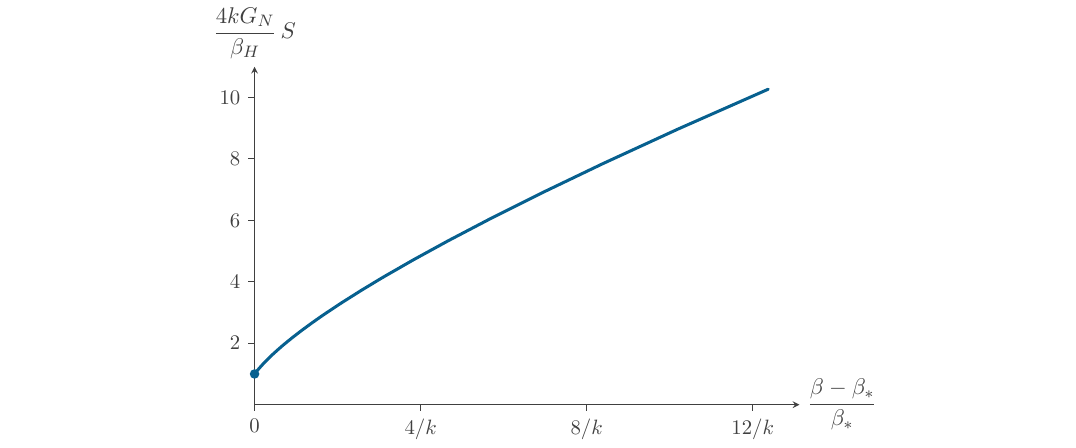}}
 \caption{Entropy of the string star as a function of $(\beta-\beta_*)/\beta_*$ where $\beta_*$ is the flat-space Hagedorn inverse temperature and the dot corresponds to the exact solution at $b=1$.}
 \label{fig:entropy-temperature}
\end{figure}

Let us now evaluate the entropy of the string star solutions considered in the previous section. Using the definition of the perturbations in \eqref{eq:phidef} together with the general form of the solutions in \eqref{eq:phi_sols}, we find that the entropy is given by 
\eq{
S = \frac{\beta}{16\pi k G_ N} \int d\varphi \Big[ e^\rho (\phi_1' + \phi_1) - 2(\phi_2' + 2 \phi_2 - 2\phi_3) \Big]_{\rho \to \infty} .
\label{eq:string-star-entropy}
}
Note that this expression is valid at finite $k$ provided that the boundary conditions \eqref{eq:Brown--Henneaux} hold. If we relax the boundary conditions, then \eqref{eq:string-star-entropy} remains valid to leading order in $1/k$. For the large-$k$ solutions considered in the previous section, the entropy is given by
\eq{ \label{eq:string-star-entropy-2}
  S = \frac{\beta_H \eta}{4k G_N}. 
}
where we used the fact that $\beta = \beta_H + \mathcal O(1/k)$. Thus, the string star has a nonvanishing entropy despite the condensate lacking a horizon. The entropy for the analytic and numerical solutions described in the previous section is plotted as a function of the temperature in Figure~\ref{fig:entropy-temperature}.

\subsection{Energy and the first law} \label{sec:energy}

The energy of the string star may be computed by two different methods. Although the two-dimensional effective theory does not have a time coordinate conjugate to the energy, the latter can nevertheless be defined via
\eq{ \label{eq:E-def}
E = - \partial_\beta \log \mathcal Z \approx  \partial_\beta I_{\text{on-shell}} = \frac{1}{\beta}\big(  I_{\text{on-shell}} + S \big),
}
which is equivalent to relating the on-shell action to the free energy $\mathcal F$ via $I_{\text{on-shell}} = \beta \mathcal F$. The on-shell action reduces to a boundary term due to the equations of motion of the dilaton such that
\eq{ \label{eq:2d_action_onshell}
I_{\text{on-shell}} = \frac{2\beta}{\kappa_0^2} \int_{\partial\Sigma} ds\, e^{-2\Phi}\, n^i \nabla_i \Phi + \dots, 
}
where the $\dots$ stands for the boundary terms needed to regularize the action and yield a well-defined variational principle. Note that since the perturbations to the thermal AdS$_3$ background are linear in $1/k$, they contribute to the action at order $1/k^2$. As a result, the on-shell action is given to leading order in $1/k$ by the action of the thermal AdS$_3$ background. The latter can be computed in three-dimensions (after adding the appropriate boundary terms) and is proportional to the free energy of thermal AdS$_3$  \cite{Apolo:2025wcl}
\eq{
I_{\text{on-shell}}  = I_{3,\, \text{on-shell}} + \mathcal O(1/k^2) = \beta \mathcal F_{\text{AdS}} + \mathcal O(1/k^2), \qquad \mathcal F_{\text{AdS}} = -\frac{1}{8 G_N},
}
where $I_3$ is the three-dimensional gravitational action in \eqref{eq:3daction}. This implies that the free energy of the string star is that of thermal AdS$_3$ up to corrections of $\mathcal O(1/k^2)$ such that its energy is given in the large-$k$ approximation by
\eq{ \label{eq:energy_star}
E = - \frac{1}{8G_N} + \frac{\eta}{4 k G_N}. 
}

The sign of the $\mathcal O(1/k^2)$  corrections to the free energy of the string star is important in determining which saddle dominates in the canonical ensemble. On physical grounds, we expect these corrections to be positive, so that free energy of the string star is larger than that of thermal AdS$_3$. We can show that this must be the case by a scaling argument letting
\eq{
  \chi \to \lambda \chi, \qquad \phi_i \to \lambda^2 \phi_i,
}
where the powers of $\lambda$ are dictated by the equations of motion. Since quadratic and higher-order perturbations contribute to the action \eqref{eq:action} at order $1/k^2$, we find that
\eq{
  I  [\lambda\chi,\lambda^2\phi_i] - I_{\textrm{AdS}} = \frac{1}{k^2} \big( \lambda^2 \tilde I_1 + \lambda^4 \tilde I_2 \big) + \mathcal O(1/k^3).
}
Above, $\tilde I_2$ includes the contributions to the on-shell action that are quadratic in the perturbations $\phi_i$ as well as linear in $\phi_i$ and quadratic in $\chi$, while $\tilde I_1$ is given by
\eq{ \label{eq:I1-def}
  \tilde I_1 = \frac{\beta}{16  G_N} \int d\rho \, \sinh 2\rho \,\big( \partial_\rho \chi \partial_\rho \chi + (b^2 - 1) \chi^2 \big) > 0.
}
Stationarity of the action under changes of $\lambda$ then implies that
\eq{
  \tilde I_1 + 2 \tilde I_2 = 0.
}
It follows that the leading-order corrections to the on-shell action are proportional to $\tilde I_1$, which is a manifestly positive quantity when $b \ge 1$. As a result, the free energy of the string star satisfies to leading order in $1/k$,
\eq{ \label{eq:free_energy_star}
  \mathcal F_\star - \mathcal F_{\textrm{AdS}} = \frac{1}{2\beta k^2} \tilde I_1 > 0
}

An alternative way to obtain the energy of the string star is to
compute the charge associated with time translations in the
three-dimensional theory after analytic continuation to Lorentzian
signature with $\tau = it$. In the covariant formalism, the infinitesimal charge associated with a symmetry generated by an asymptotic Killing vector $\xi$ is given by a boundary integral\footnote{See \cite{Compere:2018aar} for a review and Appendix C of \cite{Apolo:2021wcn} for relevant formulae.}
\eq{
  \delta \mathcal Q_\xi = \frac{1}{2\kappa_0^2} \int_{\partial \Sigma}  \mathcal K[\xi, \psi, \delta \psi],
}
where $\mathcal K$ is a one-form determined from the action \eqref{eq:3daction}, $\psi$ denotes the three-dimensional fields, and $\delta \psi$ denotes their variation in the space of solutions.\footnote{The three-dimensional action must also include the nonlocal action for $\chi_1$. We assume that this action contains the kinetic term of $\chi_1$ plus additional interactions that do not depend on time derivatives of $\chi_1$. In this case, the contribution of $\chi_1$ to the gravitational charges can be easily accounted for in the covariant formalism and turns out to vanish due to the fall off of $\chi_1$.} As a result, the energy depends only on the asymptotic values of the fields. Assuming that the boundary conditions \eqref{eq:Brown--Henneaux} hold, we find that the energy is finite and manifestly integrable such that
\eq{ \delta E  = \delta \mathcal Q_{\partial_t} = \frac{1}{8\pi k G_N} \int d\varphi \,\delta\Big[ \tfrac{1}{2} e^{\rho} \big( \phi_1' - \phi_4' + \phi_4 \big) - \phi_2' - \phi_3' + 3 \phi_3  \Big]_{\rho\to\infty}.}
Integrating this expression in the space of solutions yields 
\eq{
\quad E = - \frac{1}{8G_N} + \frac{1}{8\pi k G_N} \int d\varphi \, \Big[ \tfrac{1}{2} e^{\rho} \big( \phi_1' - \phi_4' + \phi_4 \big) - \phi_2' - \phi_3' + 3 \phi_3  \Big]_{\rho\to\infty}, \label{eq:string-star-energy}
}
where $ -1/8G_N = E_{\text{AdS}}$ is the integration constant corresponding to the thermal AdS$_3$ ground state. Like the entropy \eqref{eq:string-star-entropy}, equation \eqref{eq:string-star-energy} is valid at finite $k$ provided that the boundary conditions \eqref{eq:Brown--Henneaux} are satisfied. The latter allow us to discard nonlinear combinations of the fields $\phi_i$ that vanish at infinity when the boundary conditions hold. If we do not make use of the boundary conditions, the energy \eqref{eq:string-star-energy} is still valid in the large-$k$ limit, since the aforementioned nonlinearities are of  $\mathcal O (1/k^2)$. For the string star solutions considered in the previous section, the energy agrees with \eqref{eq:energy_star} and is given by 
\eq{
  E = - \frac{1}{8G_N} + \frac{\eta}{4 k G_N}.  \label{eq:energy_star_2}
}

The entropy and the energy depend only on the asymptotic solution to the equations of motion through the parameter $\eta$. A physical solution therefore requires 
\eq{
  \eta > 0, \quad \text{or equivalently} \quad \zeta < 0,
}
as established earlier via the equations of motion in \eqref{eq:winding-density}. Furthermore, the string star satisfies the first law to leading order in $1/k$ as expected
\eq{
d S = \beta\, d E,
}
where we used the fact that $\beta = \beta_H + \mathcal O(1/k)$.  As another consistency check we note that the entropy is given by the Hagedorn formula since
\eq{
S = \beta \Delta E, \qquad \Delta E = E - E_{\text{AdS}} = \frac{\eta}{4 k G_N},
}
where $\Delta E$ denotes the energy above the thermal AdS$_3$ background. 

Furthermore, we can compute the specific heat near the flat-space Hagedorn temperature using the results of Section \ref{se:analytic-low-temp}. In order to do this, we note that near this temperature, the integrated winding density \eqref{eq:pert-eta} can be written in terms of $\beta$ as
\eq{ \label{eq:pert-eta-2}
 \eta = 1 + 8 k c_v \bigg(\frac{\beta - \beta_*}{\beta_*}\bigg), \qquad c_v = \frac{K_{-1} - K_2}{6}.
}
Thus, the energy and entropy of the condensate are linear expressions in the inverse temperature to leading order in $\beta - \beta_*$ such that
\eq{
E = E_{\textrm{AdS}} + \frac{1}{4k G_N} + \frac{2 c_v}{G_N} \bigg(\frac{\beta - \beta_*}{\beta_*}\bigg) , \qquad S = \frac{\beta_*}{4k G_N} + \frac{2 c_v}{G_N} (\beta - \beta_*).
}
From these expressions, we find that the specific heat near the flat-space Hagedorn temperature is given to leading order in $1/k$ by
\eq{ \label{eq:C-flat-Hagedorn}
C =- \beta^2\frac{\partial E}{\partial \beta}= - \bigg(\frac{K_{-1} - K_2}{3}\bigg) \frac{\beta_*}{G_N} < 0, \qquad \frac{8 k|\beta - \beta_*|}{\beta_*} \ll 1.
}
Note that this expression is valid for $\beta$ slightly above or below the flat-space Hagedorn inverse temperature $\beta_*$, which is also true for \eqref{eq:pert-eta-2} as described in Section \ref{se:analytic-low-temp}. In the next section we will show how this is related to stability in the canonical and microcanonical ensembles.   

Finally, we note that at $b = 1$ we can solve for the free energy analytically using \eqref{eq:I1-def} and \eqref{eq:free_energy_star} to obtain
\begin{equation}
\beta(\mathcal F_\star-\mathcal F_{\rm AdS})\big|_{b=1}
 =\frac{\pi\sqrt{\alpha'}}{8G_N k^2}\big[1+\mathcal O(1/k)\big].
 \label{eq:canonical-b1-action}
\end{equation}

\subsection{Stability in the canonical and microcanonical ensemble} \label{sec:canonical-instability}

The negative specific heat identified above makes the string star unstable in contact with a heat bath. A star that absorbs a small amount of energy cools relative to the bath, favoring further absorption. Does this instability persist when the star is in isolation? At fixed energy the question is then whether the star can increase its entropy by redistributing the winding condensate. We now compare the two ensembles in this subsection.

\subsubsection*{Canonical instability}
As shown in Section~\ref{sec:radial-negative-mode}, a uniform rescaling of the equilibrium winding profile $\chi$ is a negative mode of the fixed-$\beta$ Hessian with relative eigenvalue $-2$ for all $b$ on the nodeless branch. The string star is therefore canonically unstable even when its specific heat is positive at $b<b_c$.
This is related to the fact that the string star is a local maximum of the Euclidean action among the off-shell rescaling family of Section~\ref{sec:energy},
\begin{equation}
\frac{d^2}{d\lambda^2}
 I[\lambda\chi,\lambda^2\phi_{i}]\Big|_{\lambda=1}
 =-8\beta(\mathcal F_\star-\mathcal F_{\rm AdS})<0 .
 \label{eq:canonical-curvature}
\end{equation}

We would like to understand how the negative mode contributes to the negative value of the specific heat \eqref{eq:C-flat-Hagedorn}. 
Differentiating \eqref{eq:large-k-chi} with respect to $\beta$ gives
\begin{equation}
 \mathcal H_b v=-\beta(\partial_\beta b^2)\chi,\qquad v=\beta\partial_\beta\chi.
 \label{eq:canonical-response}
\end{equation}
where $v$ denotes the variation along the family of solutions at different temperatures.
This relates the fixed-$\beta$ Hessian on the left to the $\beta$ dependence of the winding mass on the right. The same operator that governs the one-loop fluctuations thus determines the classical response of the star to variation in temperature. Using $\eta=2\langle\chi,\chi\rangle$ and
$\beta\partial_\beta b^2=8k+\mathcal O(1)$, to leading order in $1/k$ we find
\begin{equation}
 C=-\beta^2\frac{dE}{d\beta}
 =-\frac{\beta}{kG_N}\langle\chi,v\rangle
 =\frac{\beta}{8G_N k^2}\langle v,\mathcal H_b\,v\rangle.
 \label{eq:canonical-heat}
\end{equation}
Thus, $C<0$ guarantees the existence of a negative mode, while  $C>0$ establishes positivity only along $v$.

Since the eigenspectrum of $\mathcal{H}_b$ is solved analytically at $b=1$, we expand $v=\sum_{j=1}^\infty c_j\,\delta\chi^{(j)}$
in the eigenfunction basis of \eqref{eq:radial-jacobi}.
Projecting \eqref{eq:canonical-response} onto $\delta\chi^{(j)}$ and
using $\langle\delta\chi^{(i)},-\mathcal L\delta\chi^{(j)}\rangle
=2j\delta_{ij}$ gives
\[
 c_j=-\frac{8k}{2j\,\lambda_j}\langle\delta\chi^{(j)},\chi\rangle
     =\frac{2\sqrt{2}\,k(-1)^j}{j^2\lambda_j}.
\]
Substituting into \eqref{eq:canonical-heat}, we obtain
\begin{equation}
 C\big|_{b\to1^+}
 =   \bigg(2\sum_{j=1}^{\infty}\frac{1}{j^3\lambda_j} \bigg)\frac{\beta_*}{G_N}  =  -\bigg(\frac{K_{-1} - K_2}{3}\bigg) \frac{\beta_*}{G_N}<0,
 \label{eq:canonical-slope}
\end{equation}
which reproduces \eqref{eq:C-flat-Hagedorn} using the definition of $K_a$ in~\eqref{eq:Ka-def}. At $b=1$, the specific heat is negative because the contribution of the negative rescaling mode dominates over all positive modes. For generic value of $b$, the sign of the specific heat can be read numerically from the slope of the second diagram of Figure~\ref{fig:lower-temperature-amplitudes}.
As $b$ decreases, these contributions balance at $b=b_c$, where the energy reaches a minimum and $C=0$. For $b<b_c$, the specific heat becomes positive, even though the rescaling mode retains its negative value and the string star remains unstable in the canonical ensemble.

\subsubsection*{Microcanonical stability}

Let us now show that the string star at $b=1$ is locally stable against radial fluctuations at fixed energy despite its negative specific heat. To leading order, the energy depends only on the integrated winding density $E-E_{\rm AdS}=\frac{\eta[\chi]}{4kG_N}$ where $\eta[\chi]=2\langle\chi,\chi\rangle$. The energy constraint then excludes the pure rescaling of the condensate. At the saddle point of $S=\beta E-I_{\rm{on-shell}}$, the quadratic variation of the entropy is given by the Hessian $-\delta^2 I_{\rm red}$ to leading order in $1/k$, restricted to fluctuations $\delta\chi$ satisfying $\langle\chi,\delta\chi\rangle=0$.

Using the spectrum \eqref{eq:relative-radial-spectrum}, the energy constraint fixes the amplitude of the negative mode in terms of the positive modes
\begin{equation}
\delta\chi=\sum_{j=1}^\infty a_j\,\delta\chi^{(j)},
 \qquad a_1=\sum_{j=2}^\infty\frac{(-1)^j}{j}\,a_j .
 \label{eq:micro-orthogonality}
\end{equation}
where we used 
$\langle\chi,\delta\chi^{(j)}\rangle=(-1)^{j-1}/(\sqrt{2}\,j)$.
Cauchy-Schwarz inequality gives
\begin{equation}
 \begin{aligned}
 \left.\delta^2 S\right|_E
 &= \frac{\beta_*}{4G_N k^2}
    \left(2a_1^2-\sum_{j=2}^\infty j\,\lambda_j a_j^2\right)\\
 &\leq \frac{\beta_*}{4G_N k^2}
    \left(2\sum_{j=2}^\infty\frac{1}{j^3\lambda_j}-1\right)
    \sum_{j=2}^\infty j\,\lambda_j a_j^2
 = \frac{C}{4k^2}\sum_{j=2}^\infty j\,\lambda_j a_j^2 .
 \end{aligned}
 \label{eq:fixed-energy-entropy}
\end{equation}
Since $C<0$ and $\lambda_j>0$ for $j\geq2$, every off-shell fluctuation that preserves the energy lowers the entropy, which establishes microcanonical stability.

More generally, our numerical results show that the specific
heat becomes positive for $b<b_c\simeq0.503$. To understand
the implications for microcanonical stability, recall that
$v=\beta\partial_\beta\chi$ changes the energy whenever
$C\neq0$. Therefore, we can uniquely decompose an arbitrary
fluctuation as $\delta\chi=\delta\chi_E+a v$, where
$\langle\chi,\delta\chi_E\rangle=0$ preserves the energy and $a$ is the coefficient for the energy changing mode $v$. By
\eqref{eq:canonical-response}, the two components in $\delta \chi$ are orthogonal in the quadratic action and it follows from
\eqref{eq:canonical-heat} that
\begin{equation}
\langle \delta\chi,\mathcal{H}_b\delta\chi\rangle
 =\langle\delta\chi_E,\mathcal{H}_b\delta\chi_E\rangle
 + \frac{8G_N k^2 a^2}{\beta}\, C .
 \label{eq:ensemble-stability}
\end{equation}
When $C>0$, the energy constraint cannot remove the negative direction in $\mathcal{H}_b$, leaving a positive direction in $\delta^2 S$. The string star is thus microcanonically unstable for $b<b_c$.

\subsection{String stars with radial nodes}
\label{sec:nodal-stars}

In addition to the nodeless condensates studied in previous sections, \eqref{eq:large-k-chi} admit a discrete family of radially excited string stars labeled by the number $n$ of interior zeros or nodes of the field $\chi$. Note that every interior zero of $\chi$ must be simple since $\chi=\chi'=0$ at any finite radius would imply that $\chi$ vanishes identically. Without loss of generality, we choose $\chi(\rho_0)>0$ such that the asymptotic coefficient of $\chi$ in \eqref{eq:chi-asymptotic}, which we now denote by $\gamma_n$, has sign $(-1)^n$. Although the winding field changes sign at each node,
the potential $\mathcal U$ still increases monotonically towards zero
and each oscillation contributes positively to the integrated
winding density $\eta_n$. The latter is obtained by integrating \eqref{eq:U} as in \eqref{eq:winding-density} and yields
\begin{equation}
 \eta_n(b) = -\frac{\zeta_n(b)}{2} > 0.
 \label{eq:nodal-flux}
\end{equation}
Consequently, the leading excitation energy and entropy defined respectively in \eqref{eq:energy_star_2} and \eqref{eq:string-star-entropy-2}, as well as the specific heat, are given by
\begin{equation}
 4kG_N\bigl(E_n - E_{\mathrm{AdS}}\bigr)
 = \frac{4kG_N}{\beta_H}\,S_n = \eta_n(b),
 \qquad
 \frac{G_N}{\beta_H}\,C_n = -\frac{1}{b}\frac{d\eta_n}{db},
 \label{eq:nodal-thermo}
\end{equation}
where we used the fact that $\beta_H = 4\pi \sqrt{\alpha'} + \mathcal O (1/k)$.

\begin{figure}[!htbp]
 \centering
 \includegraphics[width=.98\textwidth]{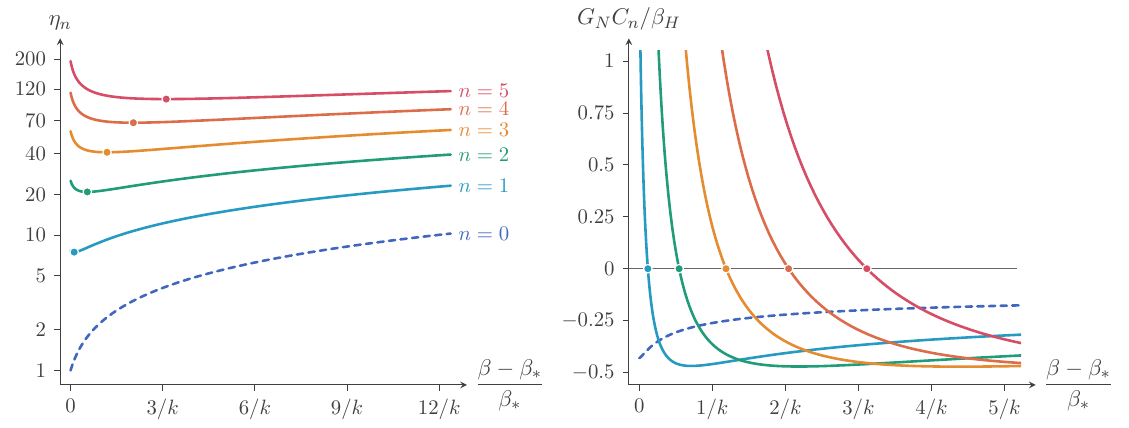}
 \caption{Integrated winding density $\eta_n$ on a logarithmic scale (left) and specific heat $C_n$ near its zeros (right). The energy above thermal AdS$_3$ and the entropy are both proportional to $\eta_n$ according to \eqref{eq:nodal-thermo}. Dots mark the same solutions in the two panels and the dashed curve corresponds to the
 nodeless branch.}
 \label{fig:nodal-heat}
\end{figure}

We use adaptive collocation and two-sided shooting to solve \eqref{eq:large-k-chi} numerically for winding fields with $n=0,\dots,5$ number of nodes and inverse temperatures in the range $1\le b\le 10$ \cite{HPAdS3Numerics}. As shown
in Table~\ref{tab:nodal-heat} and Figure~\ref{fig:nodal-heat}, higher-node solutions carry larger energy and entropy at fixed $b$, while varying $b$ at fixed $n$ reveals a qualitative contrast with the nodeless branch. Indeed, whereas the nodeless solution gains energy monotonically upon cooling, each excited condensate with $n=1,\dots,5$ initially loses energy, reaches a minimum at $b=b_{*,n}$, and then gains energy. It follows from \eqref{eq:nodal-thermo} that the specific heat is positive for $b<b_{*,n}$ and negative for $b>b_{*,n}$. 

In order to understand the nearly uniform spacing of the values of $b_{*,n}$ in Table~\ref{tab:nodal-heat}, we consider string stars with a large number of radial nodes obtained by taking $k\to\infty$ first and then $n,b\to\infty$ at fixed
$b/n > 0$. In this limit, the winding field oscillates rapidly compared with the variation of the potential, allowing us to solve the equations of motion \eqref{eq:large-k-chi} in the WKB approximation. As shown in \cite{HPAdS3Numerics}, we find that the location and value of the minimum energy are given at leading order in the large-$k$ and large-$n$ expansions by
\begin{equation}
 b_{*,n} =  0.926\,n, \qquad E_{n,\min} - E_{\mathrm{AdS}} = 0.838\,\frac{n^2}{kG_N}. \label{eq:nodal-minimum}
\end{equation}
Thus, the minimum excitation energy scales quadratically with the number of nodes.
\begin{table}[!htbp]
 \centering
 \renewcommand{\arraystretch}{1.08}
 \begin{tabular}{ccccccc}
 \toprule
 $n$ & $\gamma_n(1)$ & $\eta_n(1)$ & $G_N C_n(1)/\beta_H$
     && $b_{*,n}$ & $\eta_n(b_{*,n})$ \\
 \midrule
 0 &    $2\sqrt{2}$ &   $1$       &  $-0.431$ && --- & --- \\
 1 &  $-20.067$ &   $7.726$ &   $1.439$ && $1.393$ &   $7.487$ \\
 2 &   $64.137$ &  $25.247$ &  $10.943$ && $2.316$ &  $20.861$ \\
 3 & $-147.510$ &  $58.641$ &  $33.194$ && $3.241$ &  $40.956$ \\
 4 &  $282.643$ & $112.973$ &  $73.302$ && $4.166$ &  $67.764$ \\
 5 & $-481.983$ & $193.303$ & $136.372$ && $5.091$ & $101.283$ \\
 \bottomrule
 \end{tabular}
 \caption{Boundary data and specific heat at $b=1$, followed by the location and value of the interior minimum of $\eta_n$. The nodeless branch has no such minimum in the range studied.}
 \label{tab:nodal-heat}
\end{table}

\section{The Phase Structure}
\label{sec:hp-btz}

In this section, we study the canonical phase structure of string theory on $\mathrm{AdS}_3$ with pure NS-NS flux in the presence of winding string condensates. By a modular $S$-transformation that exchanges the thermal and spatial cycles of the boundary torus, we obtain spatial winding condensates on Euclidean BTZ black holes at temperatures well below the Hawking--Page temperature. We show that the thermal AdS$_3$ and BTZ black holes remain the dominant saddles below and above the Hawking--Page temperature at large $k$. Finally, we comment on a possible interpolation between thermal and spatial winding solutions and propose that near the Hagedorn temperature, the string star acts as an unstable saddle mediating
the nonperturbative decay of overheated thermal $\mathrm{AdS}_3$ into a BTZ black hole.

\subsection{Three saddles near \texorpdfstring{$\beta_H$}{βH}: string stars, thermal \texorpdfstring{AdS$_3$}{AdS3}, and BTZ}

Thus far, we have seen three types of semi-classical solutions near the Hagedorn temperature: thermal AdS$_3$, the string stars, and nonrotating BTZ black holes.  In this section, we compare the sizes, entropy, and free energies of these solutions and show that the string star cannot provide a microscopic description of black holes in this regime. 

In contrast with Schwarzschild black holes, nonrotating BTZ black holes cool as they shrink since 
\eq{ \label{eq:beta-map}
\beta_{\mathrm{BTZ}} = \frac{2\pi\ell^2}{r_+},
} 
where $r_+$ is the horizon's radius. It follows that a BTZ black hole with a string-scale horizon lies at a much lower temperature $\beta_{\mathrm{BTZ}} \simeq \pi k\sqrt{\alpha'}$ than the Hagedorn temperature of the string star $\beta \simeq 4\pi\sqrt{\alpha'}$ since $k \gg 1$. Put differently, a BTZ black hole near the Hagedorn temperature has a horizon radius that is much larger than the string scale, the AdS scale, and the size of the string star, namely
\eq{
  r_+ \simeq \frac{k\sqrt{\alpha'}}{2} \simeq \frac{\ell \sqrt{k}}{2}\gg r_{\star}\sim \ell ,
}
where $r_{\star}$ is the size of the string star given in \eqref{eq:size-b1-star}. We furthermore note that, near the Hagedorn temperature, the entropy of the string star is suppressed by a factor of $1/k^2$ relative to the entropy  of the BTZ black hole
\eq{
\frac{S}{S_{\textrm{BTZ}}}  = \frac{4\eta}{k^2}   + \mathcal O(k^{-3}),\qquad S_{\mathrm{BTZ}} = \pi r_+/2G_N
}
where $\eta \ll k$ from consistency of the large-$k$ approximation.

Relatedly, the free energy of the string star is much larger than that of a BTZ black hole near the Hagedorn temperature, the latter of which remains the dominant saddle in the canonical ensemble. In the large-$k$ approximation, the free energy of the BTZ hole is given by
\eq{
  \mathcal F_{\mathrm{BTZ}} = -\frac{r_+^2}{8G_N \ell^2} \simeq -\frac{k}{32 G_N}.
}
On the other hand, as shown in \eqref{eq:free_energy_star}, the free energy of the string star is given by that of thermal AdS$_3$ up to positive-definite corrections of order $1/k^2$. Consequently, the free energies of the three saddles satisfy
\begin{equation}
    \mathcal F_{\rm BTZ}<\mathcal F_{\rm AdS}<\mathcal F_\star,
  \qquad
  \mathcal F_\star-\mathcal F_{\rm AdS}
  =\mathcal O\left(\frac{1}{G_N k^2}\right).
\end{equation}

At large $k$, the parametric mismatch in size, entropy, and free energy thus rules out a direct identification of the string star near the Hagedorn temperature with the undeformed BTZ black hole at the same temperature.

\subsection{Spatial winding condensates on BTZ}

Let us now consider a BTZ black hole at the much lower temperature
for which $2\pi r_+ \simeq \beta_H$. In this regime, the string mode
winding once around the spatial circle becomes light near the horizon
\cite{Berkooz:2007fe,Rangamani:2007fz}. By exchanging the thermal
and spatial cycles of the boundary torus, the modular
$S$-transformation maps the string star in thermal AdS$_3$ to a
condensate of this mode on Euclidean BTZ
\cite{Urbach:2023npi,Agia:2023skp}. It has been conjectured
that the two condensates can be continuously connected by a family
of Euclidean saddles as the temperature is varied at fixed $k$ and
NS flux \cite{Urbach:2023npi}. If such a family exists, it could
provide an alternative realization of the black hole/string
correspondence in AdS$_3$.

Let us consider a string winding on the spatial circle of the Euclidean BTZ black hole. The metric and Kalb--Ramond field of the undeformed BTZ black hole can be written as
\eq{ \label{eq:btz}
d s_3^2=\ell^2d\rho^2 + (r_+/\ell)^2 \sinh^2\rho\,d\tau^2 + r_+^2 \cosh^2\rho\,d\varphi^2,  \qquad B_3=i (r_+^2 / \ell) \sinh^2\rho\,d\tau\wedge d\varphi,
}
where $r_+$ is the radius of the horizon. This solution is locally equivalent to the thermal AdS$_3$ background \eqref{eq:bg}, the latter of which reproduces \eqref{eq:btz} via the change of coordinates
\eq{\label{eq:btz-map}
 (\tau, \varphi) \mapsto \Big(r_+\varphi, -\frac{r_+}{\ell^2}\tau\Big), \qquad \beta \mapsto 2\pi r_+.
}
However, the global properties of these solutions differ as it is the thermal rather than the spatial circle that becomes contractible in the BTZ geometry. Smoothness of the horizon requires $\tau \sim \tau + \beta_{\textrm{BTZ}}$ with $\beta_{\textrm{BTZ}}$ given in \eqref{eq:beta-map}.

A string winding around the spatial circle of the BTZ black hole corresponds to a string winding around the thermal circle of AdS$_3$ after swapping the thermal and spatial circles \eqref{eq:btz-map}. As a result, the string is described by the same effective action \eqref{eq:action} where the AdS inverse temperature is replaced by \eqref{eq:btz-map}. Likewise, the mass of the winding mode is given by \eqref{eq:mass_string} together with \eqref{eq:btz-map} so that~\cite{Berkooz:2007fe}
\eq{
\ell^2 m^2 = 4(k-2)\Big(  \frac{w^2r_+^2 }{4 \alpha'}  - 1\Big).
}
We see that the winding one mode is stable provided that $r_+ \ge r_H$ where $r_H$ is proportional to the string length and related to the  modular $S$-transformation of the Hagedorn temperature via
\eq{
r_H^2 = \alpha' \Big(4 - \frac{1}{k-2} \Big) = \frac{\beta_H^2}{4\pi^2}.
}
Parametrizing the departure from $r_H$ as in \eqref{eq:near-hagedorn-b} via
\eq{ \label{eq:rplus_def}
  r_+^2 = r_H^2 + \frac{\alpha'}{k} b^2,
}
then guarantees that the equations of motion \eqref{eq:large-k-chi}, the boundary conditions of the $\chi$ and $\phi_i$ fields in \eqref{eq:Brown--Henneaux}, \eqref{Uinfinity} and \eqref{eq:origin-expansion}, as well as the solutions for $\chi$ and $\mathcal U$ are unchanged. 

The analytic and numeric solutions obtained in Section \ref{sec:largek} also describe spatial winding condensates on BTZ but at a different temperature from their AdS counterparts, namely
\eq{\label{eq:btz-temperature}
 \beta_{\rm BTZ}  =   \pi k\sqrt{\alpha'}\bigg(1-\frac{b^2-1}{8k}+\mathcal O\big(k^{-2}\big)\bigg),
}
such that the requirement $b \ge 1$ derived from the boundary conditions now gives a lower bound on the temperature. In particular, the $b=1$ analytic solution in \eqref{eq:b1-string-frame} yields a spatial winding condensate on the BTZ black hole with metric, $B$-field, and dilaton
\eq{
\begin{aligned}\label{eq:btz-b1-fields}
 ds_{\star}^2
 &=\ell^2d\medhat\rho^2+ \frac{r_+^2}{\ell^2}\sinh^2\medhat\rho \left(1-\frac{\tanh^2\medhat\rho}{k}\right)d\tau^2 +r_+^2\cosh^2\medhat\rho \left(1-\frac1k\right)d\varphi^2, \\
 B_{\star} &= i \ell^{-1} r_+^2 \sinh^2\medhat\rho \left(1-\frac1k\right)d\tau\wedge d\varphi,\qquad \,e^{2\Phi_{\star}} = e^{2\Phi_0}\bigg(1  + \frac{\sech^2\medhat\rho}{2k}\bigg),
\end{aligned}
}
where we used the map \eqref{eq:btz-map} and $\medhat\rho = \rho-\rho_0=\rho+1/(2k)+\mathcal O(k^{-2})$ is the radial coordinate with shifted origin.

The thermodynamic properties of the winding string condensate can also be obtained from the AdS expressions using \eqref{eq:btz-map}. As described in Section \ref{sec:energy}, the on-shell action of the condensate is given, to leading order in the large-$k$ approximation, by the action of the undeformed background. The latter was evaluated in \cite{Apolo:2025wcl} and shown to reproduce the free energy of the BTZ black hole such that
\eq{
I_{\textrm{on-shell}} =  \beta_{BTZ} \mathcal F_{\textrm{BTZ}} + \mathcal O(1/k^2) , \qquad \mathcal F_{\textrm{BTZ}} = - \frac{\pi^2 \ell^2}{2 G_N } \frac{1}{\beta_{\textrm{BTZ}}^{2}} = - \frac{r_+^2}{8\ell^2 G_N},
}
The free energy of the condensate is that of the BTZ black hole up to corrections of order $1/k^3$ since the inverse temperature scales linearly in $k$. The corrections can be shown to be positive-definite following the argument in Section \ref{sec:energy} such that
\eq{
  \mathcal F_{\textrm{BTZ+winding}} = \mathcal F_{\textrm{BTZ}} + \mathcal O\bigg(\frac{1}{G_N k^3}\bigg) > \mathcal F_{\textrm{BTZ}}.
}
Consequently, at inverse temperatures \eqref{eq:btz-temperature}, the condensate is a subdominant saddle with respect to the BTZ and thermal AdS backgrounds. This mirrors the behavior observed for the winding condensate on thermal AdS near the Hagedorn temperature, which is also subdominant in this regime, as illustrated in Figure~\ref{fig:canonical-free-energy}. 

Let us now consider the entropy and the energy of the spatial winding condensate, which can be determined from the general expressions in \eqref{eq:entropy_def} and \eqref{eq:E-def}. Using the map \eqref{eq:btz-map} together with \eqref{eq:beta-map} we find that the entropy is a boundary quantity that is given by
\eq{
  S = -   \frac{2\pi^2\ell^2}{\kappa_0^2\beta_{\textrm{BTZ}}} \int_{\partial \Sigma} dx  \sqrt{\gamma_\partial} \, n_i K^i - 2 I_{\textrm{on-shell}},
}
where $K^i$ is defined in \eqref{eq:K-def}. The first term is given by minus \eqref{eq:string-star-entropy-2} with $\beta \mapsto 4\pi^2\ell^2 / \beta_{\textrm{BTZ}}$ such that, to leading order in $1/k$, we have
\eq{ \label{eq:spatial-condensate-entropy}
  S = S_{\textrm{BTZ}} \Big(1 - \frac{\eta}{k} \Big), \qquad S_{\textrm{BTZ}} = \frac{\pi r_+}{2 G_N },
}
where $r_+$ is given in \eqref{eq:rplus_def}. Note that the entropy can also be determined from the area of the horizon. In the Einstein frame, the radius of the horizon $r_h$  can be determined from the $g_{\varphi\varphi}$ component of the metric via
\eq{
 r_{h} = e^{-2(\Phi_3-\Phi_0)}\sqrt{g_{\varphi\varphi}}\big|_{\rho = \rho_0}  = r_+ \bigg(\cosh\rho_0 + \frac{\phi_4(\rho_0)}{k} \bigg) =r_+\bigg(1-\frac{\eta}{k}+\mathcal O(k^{-2})\bigg),\label{eq:btz-draft-radius}
}
where we used \eqref{eq:phidef}, \eqref{eq:phis}, \eqref{eq:winding-density}, and \eqref{eq:btz-map}. The area of the horizon in Planck units then reproduces the entropy in \eqref{eq:spatial-condensate-entropy} to leading order in the large-$k$ expansion
\eq{
S = \frac{\pi r_h}{2 G_N} = S_{\textrm{BTZ}} \bigg(1 - \frac{\eta}{k} \bigg).
}
With the entropy at our disposal, the energy of the condensate can be easily determined via \eqref{eq:E-def} such that, to leading order in $1/k$, we find
\eq{
E = \frac{1}{\beta_{\textrm{BTZ}}}\big(  I_{\text{on-shell}} + S \big) = E_{\textrm{BTZ}} \bigg(1 - \frac{2 \eta}{k} \bigg), \qquad E_{\textrm{BTZ}} = \frac{r_+^2}{8\ell^2 G_N}.
}
 
\subsection{Free energies and a possible interpolation}
\label{sec:btz-interpolation}

\begin{figure}[ht!]
 \centering
 \resizebox{0.7\textwidth}{!}{\includegraphics{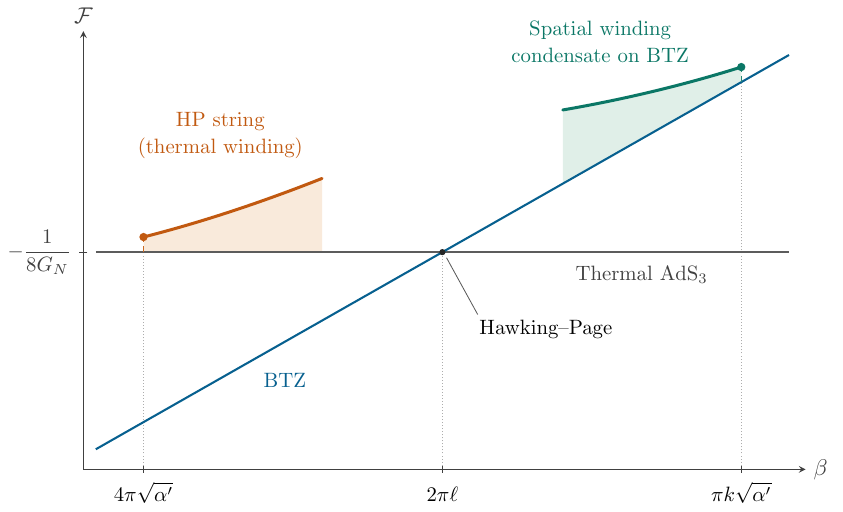}}
 \caption{Free energies of the thermal and spatial winding condensates as functions of the inverse temperature $\beta$ at large $k$. We use logarithmic scales for $\beta$ and $-\mathcal F$. The colored dots mark the thermal AdS$_3$ condensate and its dual on the BTZ black hole at $b=1$. At large $k$ and $b^2\ll k$, the condensates lie very close to the thermal AdS$_3$ and BTZ backgrounds, respectively. For clarity, we magnify both the widths of the solutions and their free energy differences from the corresponding backgrounds.
}
 \label{fig:canonical-free-energy}
\end{figure}

From the discussion in the previous two subsections, we learn that the thermal and spatial winding condensates are subdominant saddles whose free energies satisfy (see Figure~\ref{fig:canonical-free-energy})
\eqa{
\textrm{spatial winding on BTZ:} \qquad \mathcal F_{\rm BTZ+winding} &> \mathcal F_{\textrm{BTZ}} > \mathcal F_{\textrm{AdS}}, \quad \beta \simeq \pi   k \sqrt{\alpha'}, \\
\textrm{thermal winding on AdS:} \qquad  \qquad \qquad \,\,\, \mathcal F_\star &> \mathcal F_{\textrm{AdS}} > \mathcal F_{\textrm{BTZ}}, \quad \beta \simeq 4\pi \sqrt{\alpha'}.
}

It is natural to ask whether the two winding condensates can be continuously deformed into each other by varying the temperature at fixed $k$, as conjectured in \cite{Urbach:2023npi}. From a geometric perspective, it is unclear
how such an interpolation could take place, since the spatial circle is contractible in thermal AdS$_3$ while the thermal circle is contractible in Euclidean BTZ.

A different perspective on this question comes from the proposed generalization of the FZZ duality in AdS$_3$
\cite{Berkooz:2007fe,Jafferis:2021ywg,Halder:2022ykw}.
In thermal AdS$_3$, a string winding around the spatial circle can
unwind at the center of AdS$_3$, where the circle shrinks to zero
size. In the dual worldsheet description, this process is
accounted for by a condensate of strings winding around the spatial
circle. The string star introduces a thermal winding condensate
in addition to the spatial winding condensate already present in
the dual description of thermal AdS$_3$. We arrive at a similar
picture starting from Euclidean BTZ, with the roles of the two
circles interchanged. This raises the possibility that the two
branches of solutions are continuously connected as the relative strengths of the two winding interactions vary with the temperature.

Of particular interest is the self-dual Hawking--Page temperature
$\beta_{\rm HP}=2\pi\ell$, where the thermal and spatial circles
have the same proper length at the boundary. At this temperature,
the two winding operators have the same radial dependence in the
dual worldsheet description. Halder and Jafferis conjectured that
turning on both winding interactions with equal couplings defines
a nonsingular worldsheet CFT \cite{Halder:2023nlp}. The resulting
double winding condensate is manifestly invariant under the
exchange of the two circles and may therefore describe the
intermediate saddle at which the two branches meet.

Whether the two branches join smoothly at the Hawking--Page
temperature remains an open question. In a companion paper
\cite{Apolo:WIP}, we study the nonlinear backreaction of the
two winding condensates at large but finite $k$, retaining the
full $k$-dependence of the two-derivative effective theory.
Numerical results support an approximate matching of the thermal AdS$_3$ and BTZ string stars near the Hawking--Page temperature. We hope that further analysis will shed light on the proposed
interpolation and its possible relation to the double winding
condensate of \cite{Halder:2023nlp}.

\subsection{Thermal nucleation of the string star}

The hierarchy of free energies in Figure~\ref{fig:canonical-free-energy} suggests a role for both winding condensates in the decay of metastable phases. Just below the Hagedorn temperature, BTZ dominates the canonical ensemble, yet thermal AdS$_3$ remains perturbatively stable against winding fluctuations. We propose that superheated thermal AdS$_3$ can nonperturbatively decay to BTZ by thermal nucleation of a string star.

To illustrate the mechanism, consider a particle trapped in a metastable well. The particle can escape the well through thermal excitation over the barrier. The relevant Euclidean saddle describes the particle at rest at the top of the potential barrier and has a single negative mode~\cite{Affleck:1980ac}. The excess action gives the Boltzmann factor $e^{-\beta\Delta V}$ where $\Delta V$ is the height of the barrier. A small displacement to one side of the maximum returns the particle to the original well, while a displacement to the other side sends it toward the deeper minimum.

The canonical example of this mechanism in gravity is provided in \cite{Gross:1982cv}, which identified a negative mode of the Euclidean Schwarzschild solution and interpreted its imaginary contribution to the free energy as the black hole nucleation rate in hot flat space. In higher-dimensional AdS spaces, both small and large Schwarzschild-AdS black holes exist at the same temperature. Above the Hawking-Page temperature, the small black hole can likewise mediate the decay of superheated thermal AdS~\cite{Prestidge:1999uq}.\footnote{Forthcoming work~\cite{WIP} studies false vacuum decay in string theory more generally using the gravitational path integral.} In AdS$_3$, however, there is a unique smooth nonrotating BTZ black hole at each temperature without analogous small black hole solutions. Based on the winding tachyon instability of thermal AdS$_3$ above the Hagedorn temperature, \cite{Berkooz:2007fe} proposed that the condensation of the winding tachyon drives the transition from thermal AdS$_3$ to BTZ. Reference \cite{Berkooz:2007fe} further conjectured that competing thermal and spatial winding condensates give rise to an unstable intermediate phase.

\begin{figure}[htbp]
\centering
\includegraphics{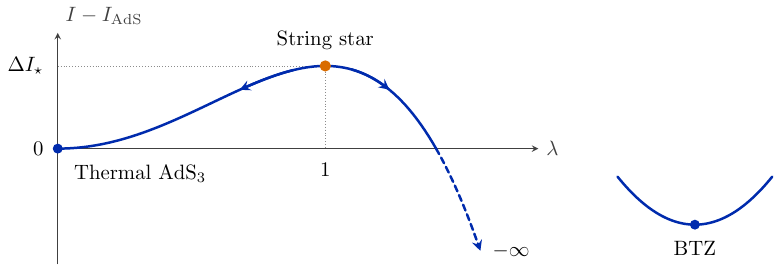}
\caption{Euclidean action at the flat-space Hagedorn temperature.
The curve on the left shows the family of off-shell configurations
generated by the rescaling in \eqref{eq:star-activation-path}. The separate curve on the right represents the
BTZ black hole, which lies outside this family, and its depth is schematic. The arrows indicate decreasing action and the dashed tail illustrates the formal continuation of the quartic action to $-\infty$.}
\label{fig:star-off-shell}
\end{figure}

We propose that the string star plays this role below the Hagedorn temperature. Indeed, the free energy of the string star lies slightly above that of thermal AdS$_3$ and the rescaling $\chi\to\lambda\chi$, $\phi_i\to\lambda^2\phi_i$ defines a negative direction of the Euclidean action.
Along this family of off-shell configurations, the argument of
Section~\ref{sec:energy} yields, to leading order in $1/k$,
\begin{equation}
 I(\lambda)-I_{\rm AdS}=\Delta I_\star(2\lambda^2-\lambda^4),
 \qquad \Delta I_\star=I_\star-I_{\rm AdS}>0 .
 \label{eq:star-activation-path}
\end{equation}
As shown in Figure~\ref{fig:star-off-shell}, the action rises from thermal AdS$_3$ at $\lambda=0$ to a maximum at the string
star saddle at $\lambda=1$ and decreases as $\lambda$ is increased further. At fixed $\lambda$, \eqref{eq:b1-string-frame} shows that the proper length of the thermal circle at the center is given by $\beta(1-\lambda^2/2k+\mathcal{O}(k^{-2}))$. Thus, a stronger condensate shortens the size of the thermal circle. Note that the large $\lambda$ region of Figure~\ref{fig:star-off-shell} has no saddle and corresponds to a formal extrapolation since weak backreaction requires $\lambda^2/k\ll1$. Furthermore, note that the BTZ black hole has a lower action than both saddles and lies outside this family of configurations.

If the string star lies at the top of the free energy barrier separating the two phases, its semiclassical contribution to the decay rate at $b=1$ would be
\begin{equation}
 \Gamma_\star\simeq\mathcal A\,e^{-\Delta I_\star},
 \qquad
 \Delta I_\star=\beta(\mathcal F_\star-\mathcal F_{\rm AdS})
 =\frac{\pi\sqrt{\alpha'}}{8G_N k^2}
   \bigl[1+\mathcal O(k^{-1})\bigr],
 \label{eq:star-activation-rate}
\end{equation}
where we used \eqref{eq:canonical-b1-action} and $\mathcal A$ depends on the one-loop determinant and the real-time dynamics of the instability. The validity of the semiclassical approximation requires $1\ll k^2\ll\sqrt{\alpha'}/G_N$, in which case the mean waiting time for this channel is exponentially long.

The exchange of cycles described in the previous section suggests that supercooled BTZ could likewise decay to thermal AdS$_3$ by mediating a spatial winding condensate before the onset of spatial winding instability~\cite{Rangamani:2007fz}. The exchange maps the negative mode to a rescaling of the spatial condensate and preserves the Euclidean action. Thus, supercooled BTZ has the same leading exponent decay rate as overheated AdS$_3$ at the dual temperature.

The rescaling parameter $\lambda$ labels off-shell configurations and has no direct interpretation as time. 
Once the string star has nucleated, a small fluctuation can drive the star away from thermal equilibrium. The negative specific heat found in Section~\ref{sec:canonical-instability} suggests the following Lorentzian evolution. Suppose the star equilibrates internally faster than it exchanges energy with the bath, a small energy gain cools it relative to the bath and favors further absorption. In this quasistatic picture the star evolves towards larger $b$ solutions while the temperature of the bath remains fixed.
From numerical results, we know that the thermal circle shrinks as $b$ increases, pointing to the direction of a change of topology. However, weak backreaction breaks down at $b\sim \sqrt{k}$ where we lose control of the evolution. Nevertheless, the overall thermodynamic preference for BTZ makes it a plausible endpoint
of the proposed decay. A worldsheet description of competing winding condensates \cite{Berkooz:2007fe,Halder:2023nlp} may help explain how the contractible cycle changes.

If we consider the embedding of AdS$_3$ in ten dimensional string theory, additional saddles arise in type IIB supergravity on asymptotically
AdS$_3\times S^3\times T^4$ spacetimes. 
In particular, reference~\cite{Bena:2024gmp}
constructed analytic solutions preserving a $U(1)\times U(1)$
subgroup of the $SO(4)$ isometry of $S^3$, including the black pole, black belt, and black bi-pole. Reference \cite{Dias:2025csz} numerically constructed a distinct family of
localized black holes preserving $SO(3)$. These saddles are
subdominant in the canonical ensemble and could provide competing
decay channels. Ranking the decay channels would require
a comparison within the same setup, including string
corrections to the black hole solutions and a count of the 
negative modes of each saddle.\footnote{For a formal comparison of the free energy at the flat space Hagedorn temperature, equations~(3.27), (3.32), and (3.35) of
\cite{Bena:2024gmp} give $8G_N(\mathcal F-\mathcal F_{\rm AdS})\simeq 4/k$, $2/\sqrt{k}$,
and $8/k$ for the black pole, black belt, and black bi-pole, respectively. The six-dimensional Schwarzschild approximation to the $SO(3)$ family of solutions gives a normalized excess of order
$k^{-3/2}$~\cite{Dias:2025csz}. All of these expressions are parametrically larger than the $1/(4k^2)$ behavior of the string star and may result in exponentially smaller decay rates at large $k$.} 
A related possibility is that the string star itself becomes unstable to localization on $S^3$, in analogy with the Gregory-Laflamme instability \cite{Gregory:1993vy,Urbach:2022xzw}. The angular momentum on $S^3$ can lift the radial negative mode. It would be interesting to investigate whether, as the star absorbs energy and cools after nucleation, it can develop a zero mode which signals a possible bifurcation to string stars localized on $S^3$.

\subsection*{Acknowledgements}
We thank Yiming Chen, Jinwei Chu, Huajia Wang, and Zhenbin Yang for useful discussions. Frontier AI models were used to assist with mathematical derivations, numerical calculations, and editing. The authors take full responsibility for the content of this work. L.A.~is supported by the Beijing Natural Science Foundation International Scientist Project No.~IS24015. W.S.~and W.-X.~L.~are supported by the NSFC special fund for theoretical physics No.~12447108. W.S.~is also supported by NSFC grant No.~12647102. X.S.~is supported by the University of Washington. F.X.~is supported by Beijing Natural Science Foundation No.~JR26001 and NSFC grant No.~12205159.

\appendix
 
\section{Matching string stars from the worldsheet}
\label{app:matchingWS}

In this appendix, we compare our analytic solution \eqref{eq:exactb1} with the numerical solution studied in \cite{Agia:2023skp} at the flat-space inverse Hagedorn temperature $\beta_*= 4\pi\sqrt{\alpha'}$. At this temperature, the couplings of the winding $(\pm)$ and transverse graviton $(0)$ operators can be chosen to satisfy $f_\ast^{(+)} (p) = f_\ast^{(-)}(p)= -f_\ast^{(0)}(p) \equiv f_\ast(p)$, where $p$ is the radial momentum. We will show that the equation satisfied by $f_\ast(p)$ reproduces \eqref{eq:b1-direct-reduction} in position space after an appropriate normalization.

We begin by noting that, in terms of Legendre functions, the radial harmonics and transform of Section~4.3 of \cite{Agia:2023skp}
are given by
\begin{align}
 \varphi_p(\rho)&=2\sqrt{2\pi p\tanh(\pi p)}\,
 P_{-1/2+ip}(\cosh 2\rho), \qquad
 \mathcal L\varphi_p=-(1+4p^2)\varphi_p, \label{eq:aj-basis}\\
 \widetilde f(\rho)&=\int_0^\infty\frac{dp}{2\pi}\,f(p)\varphi_p(\rho),
 \qquad \quad f(p)= \frac{1}{2} \int_0^\infty d\rho\,\sinh2\rho\,\widetilde f(\rho)\varphi_p(\rho).
 \label{eq:aj-transform}
\end{align}
The semiclassical three-point kernel in the worldsheet beta functions is precisely the overlap of three radial harmonics such that
\eq{\label{eq:aj-kernel}
 T(p,q,r)\equiv \frac{1}{2} \int_0^\infty d\rho\,\sinh2\rho\,\varphi_p\varphi_q\varphi_r
 =\frac{\displaystyle\prod_{\epsilon_i=\pm1}
 \Gamma\!\left(\frac14+\frac i2(\epsilon_1p+\epsilon_2q+\epsilon_3r)\right)}
 {4\sqrt{2}\,\pi^2\,|\Gamma(2ip)\Gamma(2iq)\Gamma(2ir)|}.
}
This identity follows from eqs.~(1) and (2) of \cite{Bros:2009bz} with $d=2$ and $u=\cosh 2\rho$. We can now express eq.~(3.108) of \cite{Agia:2023skp} as
\eq{\label{eq:aj-momentum}
 \left(p^2+\tfrac14\right)f_*(p)
 =h\int_0^\infty\frac{dq}{2\pi}\int_0^\infty\frac{dr}{2\pi}\,
 T(p,q,r)f_*(q)f_*(r),
}
where $h=K^{3/4}c_K$ with $K=k-2$ and the large-$k$ value of $c_K$ given in terms of Euler's constant $\gamma_E$ by $c_K=1-\gamma_{\rm E}/K$.

We now note that by \eqref{eq:aj-kernel}, the double integral in \eqref{eq:aj-momentum}
is the radial transform of $\widetilde f_*^2$. Since $p^2+1/4$
corresponds to $-\mathcal L/4$, we obtain
\eq{\label{eq:aj-local}
 \mathcal L\widetilde f_*=-4h\,\widetilde f_*^2.
}
Comparison with \eqref{eq:b1-direct-reduction} then fixes the relative
normalization on the positive branch of solutions of \eqref{eq:exactb1} such that
\eq{\label{eq:aj-dictionary}
 \widetilde f_*^{(\pm)} = \frac{\sqrt{2}\,\chi}{h}
 =\frac{\sech^2\rho}{K^{3/4}c_K},\qquad
 \widetilde f_*^{(0)}=\frac{2\mathcal U}{h}=-\widetilde f_*^{(\pm)}.
}
Thus, the transverse graviton coupling measures the combination $\mathcal U$ of the metric and Kalb--Ramond field perturbations that enters the winding mass.

\bibliographystyle{JHEP}
\bibliography{refs.bib}

\end{document}